\documentclass{iopjournal}

\usepackage[utf8]{inputenc}
\usepackage[T1]{fontenc}
\usepackage[english]{babel}
\usepackage{microtype}
\usepackage{booktabs}
\usepackage{flafter}  

\usepackage{array}
\usepackage{graphicx}
\usepackage{comment}
\newcommand{\figureornote}[2]{%
  \IfFileExists{#2.pdf}{\includegraphics[width=#1]{#2.pdf}}{%
  \IfFileExists{figures/#2.pdf}{\includegraphics[width=#1]{figures/#2.pdf}}{%
  \fbox{\parbox{\dimexpr#1-2\fboxsep-2\fboxrule}{\centering\vspace{2cm}%
  \texttt{\detokenize{#2}.pdf}: produced by notebooks 06 and 07\vspace{2cm}}}}}}
\usepackage{amsmath}
\usepackage[safe]{tipa}
\usepackage{siunitx}
\usepackage[numbers,sort&compress]{natbib}
\renewcommand{\orcid}[1]{\href{https://orcid.org/#1}{%
  \IfFileExists{orcid.pdf}{\includegraphics[width=8pt]{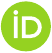}}{%
  \IfFileExists{figures/orcid.pdf}{\includegraphics[width=8pt]{figures/orcid.pdf}}{%
  \textsuperscript{\,iD}}}}}
\newcommand{\new}[1]{#1}
\newenvironment{newtext}{}{}
\makeatletter
\let\kernel@begin\begin
\let\kernel@document\document
\makeatother
\usepackage{arabtex}      
\usepackage{utf8}
\setcode{utf8}
\makeatletter
\let\begin\kernel@begin
\let\document\kernel@document
\AtBeginDocument{\setarab}
\makeatother
\renewcommand{\articletype}[1]{{\vspace*{-8mm}\noindent \Large \sf Journal of Neural Engineering}

\vspace*{8mm}\noindent{\scriptsize \sf{\bfseries \MakeUppercase{#1}}}}

\begin{document}

\articletype{Paper}

\title{DarijaEEG: An EEG Corpus of Imagined and Articulated Speech in Moroccan
Darija, with a Reproducible Decoding Benchmark}

\author{Sanae Belfrouh$^1$\orcid{0009-0007-0740-2511}, Fatima Zahra Salmam$^1$\orcid{0000-0003-2822-7461},
Rahhal Errattahi$^1$\orcid{0000-0002-5897-6853}, Owais Mujtaba Khanday$^{2,3}$\orcid{0000-0002-0961-0046},
Mohamed Baha Ben Ticha$^{2,3}$\orcid{0009-0003-1440-8314}, Marc
Ouellet$^{4,5}$\orcid{0000-0001-5117-1094} and Jose A.
Gonzalez-Lopez$^{2,3,\new{*}}$\orcid{0000-0002-5531-8994}}

\affil{$^1$Laboratory of Information Technologies, National School of Applied
Sciences El Jadida, Chouaib Doukkali University, El Jadida, 24000, Morocco}

\affil{$^2$Department of Signal Theory, Telematics and Communications, University
of Granada, ETS Ingenier\'ias Inform\'atica y de Telecomunicaci\'on, C./ Periodista
Daniel Saucedo Aranda s/n, Granada, 18071, Spain}

\affil{$^3$Center for Research in Information and Communication Technologies
(CITIC), University of Granada, C./ Periodista Rafael G\'omez Montero s/n,
Granada, 18071, Spain}

\affil{$^4$Mind, Brain and Behavior Research Center (CIMCYC), University of
Granada, Campus Universitario Cartuja s/n, Granada, 18071, Spain}

\affil{$^5$Department of Experimental Psychology, University of Granada, Campus
Universitario Cartuja s/n, Granada, 18071, Spain}

\affil{$^*$Author to whom any correspondence should be addressed.}

\email{\new{joseangl@ugr.es}}


\begin{abstract}
\textbf{\textit{Objective.}} Imagined-speech brain--computer interfaces are
evaluated almost entirely on Indo-European languages and on corpora recorded in a
single session. We release DarijaEEG, to our knowledge the first EEG corpus of
imagined and articulated speech in Moroccan Darija, together with a reproducible
decoding benchmark.
\textbf{\textit{Approach.}} One native speaker produced fifteen care-giving words
(requests, needs, states, yes and no), imagined and articulated, fifteen times each
per condition in each of eight sessions on separate days: \num{1797} imagined and
\num{1796} articulated trials of 64-channel EEG with synchronised audio, released
in XDF and BIDS. The corpus was validated independently of any decoding. The
benchmark \new{predefines} leave-one-session-out and sub-block \new{partitions}, balanced accuracy
reported with the detectability bound implied by sample size, and reference
results for ten representations and two convolutional networks, with nested
pipeline selection and temporal, spectral and electrode controls.
\textbf{\textit{Main results.}} Event timing was stable to \SI{1.1}{\milli\second},
and the visual evoked response to the written cue was consistent across the eight
days. Articulated speech decoding reached \SI{30.5}{\percent} balanced accuracy across
sessions (chance \SI{6.7}{\percent}). Imagined speech decoding reached \SI{7.6}{\percent} under nested selection
($p = 0.056$), at the resolution limit of the corpus, and none of the ten
representations and two convolutional networks evaluated performed above chance
after correction for the configurations searched. Imagery nonetheless produced a
theta-to-beta desynchronisation, strongest in mu over left central electrodes and
without the low-gamma increase of articulation. Three apparently positive
imagined-speech results did not survive the controls of the benchmark.
\textbf{\textit{Significance.}} DarijaEEG gives Darija imagined-speech research a
common starting point: a multi-session corpus, \new{predefined partitions}, reference results,
code that recomputes every number, and an evaluation protocol that separates real
decoding gains from pipeline selection and artifact.
\end{abstract}
\section{Introduction}
\label{sec:intro}

\new{Losing the ability to speak, through amyotrophic lateral sclerosis, a brainstem stroke or another motor disorder, removes the most direct channel a person has to communicate with other people. The loss is not always complete: people with dysarthria can still attempt to speak, although their speech becomes slow, effortful or unintelligible, whereas people with anarthria, as in the locked-in syndrome, can no longer produce any usable speech output. For both groups, decoding speech from brain activity could restore part of that channel.}

\new{Speech neuroprostheses are brain-computer interfaces that record neural activity from speech-related cortex while the user attempts to speak, and translate it into text \citep{willett2023,card2024}, a synthesised voice or the movements of a digital avatar \citep{metzger2023}. Implanted systems now do so from electrocorticography \citep{moses2021,metzger2023} or from intracortical microelectrode arrays \citep{willett2023,card2024}, and in five years their performance has risen from 15 words per minute with a word error rate of \SI{26}{\percent} on a 50-word vocabulary \citep{moses2021} to an error rate of about \SI{2.5}{\percent} at about 32 words per minute in conversation on a \num{125000}-word vocabulary \citep{card2024}.} These systems, nonetheless, require neurosurgery, with its surgical risks and the follow-up an implant demands, and not every potential user would accept surgery for an interface \citep{huggins2011}. For the much larger group of people for whom an implant is not an option, or not yet one, the question is how much of the same information can be decoded from non-invasive recordings.

\new{The answer depends on what each user retains. For people with dysarthria, silent speech interfaces can exploit the residual sound, articulatory movement or muscle activity, alone or together with brain activity \citep{gonzalezlopez2020}; for people with no usable speech output, only brain activity remains. Among non-invasive recordings of brain activity,} scalp electroencephalography (EEG) is the most widely used: it is safe, inexpensive and portable, and its temporal resolution matches the time scale of speech. Its weaknesses are a low signal-to-noise ratio and a low spatial resolution, compounded by the fact that the cortical sources of speech are small and deep in places, and that the muscle activity associated with speech generates artifacts in the recordings.

\new{Imagined speech is the internal production of a given word or sentence without movement or sound. It is related to, but narrower than, inner speech, the spontaneous verbal thought studied in psychology \citep{aldersonday2015}, and it plays two roles in this field. For people who can no longer produce any usable speech output, speech produced internally, whether imagined or attempted without output, is the only form of speech that remains, and the natural basis for an interface that does not depend on residual movement. For healthy participants, imagined speech is the closest proxy for the speech of these users: an attempt to speak cannot be separated from movement, so imagined speech is the condition that can be recorded free of muscular activity. Intracortical recordings support this use, since imagined speech evokes a weaker version of the motor cortical activity of attempted speech \citep{kunz2025}. Its drawback is that, unlike articulated speech, it provides no external signal with which to verify what the participant actually produced.} Yet, articulated speech recorded with the same stimuli can serve as a positive control for the pipeline, since its neural and muscular correlates are stronger, and as a possible source of training data for imagined speech \citep{dekker2023,bras2024}. Paired corpora of the two conditions are therefore more useful than either condition alone \citep{zhao2015,nieto2022,valescortina2026}.

\new{Imagined speech engages much of the network used for overt speech, including premotor and sensorimotor cortex, but without the motor output and the auditory feedback that dominate overt recordings \citep{tian2010}. Intracranial studies have decoded imagined speech mainly from low-frequency power and cross-frequency features rather than from the high-gamma activity that carries overt speech \citep{martin2014,proix2022}, and at the scalp the expected signature of covert speech-motor activity is a decrease of mu and beta power over sensorimotor regions \citep{pfurtscheller1999}.}

Decoding imagined speech from EEG has been attempted for more than fifteen years \citep{dasalla2009}, recently with deep-learning architectures and EEG-specific data augmentation \citep{belfrouh2025cist,belfrouh2026isivc}, and the field has been reviewed several times \citep{panachakel2021,lopezbernal2022,belfrouh2026review}. Published corpora are mostly English \new{\citep{zhao2015,nguyen2017,clayton2020,jeong2022}}, with smaller sets in other languages such as Spanish \new{\citep{coretto2017,nieto2022,valescortina2026}}, \new{Dutch \citep{dekker2023},} Chinese \citep{zhang2024chisco} and Japanese \citep{sato2024,sato2026}. Arabic has only recently been sampled: imagined-speech datasets now exist for Arabic characters and words \citep{darwish2024chars,darwish2024words} and for five Egyptian Arabic commands \citep{metwalli2025}, all recorded in a single condition with low-density consumer headsets of 8 to 14 channels. To our knowledge, no EEG corpus of imagined or articulated speech exists for Moroccan Darija, the Arabic variety used in daily life by \SI{91.9}{\percent} of the 36.8 million inhabitants of Morocco counted in the 2024 census \citep{hcp2024}. Darija is the language of everyday spoken communication in Morocco, distinct from the Modern Standard Arabic used in formal writing, and when it is written informally it is often written in a Latin-script transliteration, Arabizi. Its phonology admits syllables whose nucleus is a consonant \citep{dell2002}, which the languages sampled so far do not. A communication interface has to work in the language its user speaks at home, so coverage is not a matter of completeness alone. Table~\ref{tab:corpora} places the present corpus among published EEG speech corpora.

\begin{table}[!htbp]
\centering
\footnotesize
\caption{EEG speech corpora compared with the present one. Data per participant
is given in the unit each paper reports. Conditions: imag., imagined; artic.,
articulated; pron., pronounced; vis., visualised. EMG: a dedicated surface EMG
derivation, not peripheral EEG electrodes. A dash means the paper does not report
the value.}
\label{tab:corpora}
\setlength{\tabcolsep}{3pt}
\renewcommand{\arraystretch}{1.15}
\begin{tabular}{@{}>{\raggedright\arraybackslash}p{2.45cm}>{\raggedright\arraybackslash}p{1.3cm}rllrl>{\raggedright\arraybackslash}p{1.0cm}@{}}
\toprule
corpus & language & part. & span & data / part. & ch. & conditions & EMG/\newline audio \\
\midrule
KaraOne\newline\cite{zhao2015}                 & English  & 14 & 1 session & ${\approx}132$ trials      & 64      & imag., artic.      & no/yes \\
\new{Coretto et~al.}\newline\cite{coretto2017} & \new{Spanish} & \new{15} & \new{1 session} & \new{${\approx}620$ trials} & \new{6} & \new{imag., pron.} & \new{no/yes} \\
\new{Nguyen et~al.}\newline\cite{nguyen2017}   & \new{English} & \new{15} & \new{1--3 sessions} & \new{100 trials/class} & \new{64} & \new{imag.} & \new{no/no} \\
\new{FEIS}\newline\cite{clayton2020}           & \new{English} & \new{21} & \new{1 session} & \new{160 trials} & \new{14} & \new{heard, imag., artic.} & \new{no/no} \\
\new{BCI Competition 2020, Track~3}\newline\cite{jeong2022} & \new{English} & \new{15} & \new{---} & \new{400 trials} & \new{64} & \new{imag.} & \new{no/no} \\
Thinking out loud\newline\cite{nieto2022}      & Spanish  & 10 & 1 day     & 500--600 trials            & 128     & inner, pron., vis. & yes/no \\
\new{DAIS}\newline\cite{dekker2023}            & \new{Dutch} & \new{20} & \new{1 session} & \new{300 trials} & \new{62} & \new{imag., artic.} & \new{no/yes} \\
Chisco\newline\cite{zhang2024chisco}           & Chinese  & 3  & 5 days    & \num{6681} trials          & 125     & imag.              & no/no \\
ArEEG\_Words\newline\cite{darwish2024words}    & Arabic   & 22 & ---       & $16\times\SI{10}{\second}$ & 14      & imag.              & no/no \\
ArEEG\newline\cite{metwalli2025}               & Egyptian Arabic & 12 & 15 runs & 375 trials          & 8       & inner              & no/no \\
\mbox{UGR-MINDVOICE}\newline\cite{valescortina2026} & Spanish  & 15 & 1--2 sessions & 910--\num{1820} trials & 64      & overt, covert      & no/yes \\
Sato et~al.~\cite{sato2024}                       & Japanese & 1  & 48 days   & 175\,h                     & 128     & overt              & yes/yes \\
Sato et~al.~\cite{sato2026}                       & Japanese & 3  & ---       & \num{1020}\,h total        & 62--128 & overt, covert      & yes/yes \\
\midrule
\textbf{DarijaEEG}\newline this work              & Darija   & 1  & 8 days    & \num{3600} trials          & 64      & imag., artic.      & no/yes \\
\bottomrule
\end{tabular}
\end{table}

\new{Table~\ref{tab:corpora} does not list the accuracies reported on these corpora: they depend on the number of classes, the task and the cross-validation scheme, and cannot be compared from one corpus to another. Even within a single corpus, a reported accuracy can mislead, because three pitfalls recur in how EEG speech-decoding results are obtained.} The first one is muscular artifacts. Overt and imagined speech differ in one essential respect: muscle movements are present in overt speech. Electromyographic activity is also captured by EEG, and this activity can easily be decoded \citep{goncharova2003,muthukumaraswamy2013}, so a pipeline that decodes articulated speech well has to show it is not decoding muscular activity. The usual demonstration compares electrode subsets, but a volume-conducted signal reaches every subset, so such a comparison cannot settle the question on its own. It nonetheless remains the most common control.

The second pitfall is temporal drift\new{, which acts at two time scales. Within a session,} when trials of the same class are recorded close together in time, a classifier can learn slow \new{changes} of the recording instead of the task, and present them as decoding \citep{porbadnigk2009}. \new{Between sessions, the same changes shift the distribution of the data, so a decoder trained on one day may fail on another; since} most corpora contain a single session per participant (Table~\ref{tab:corpora}), \new{this} is rarely tested. Methods exist that realign sessions before classification \citep{zanini2018}, or recalibrate a decoder quickly for a new speaker \citep{belfrouh2026odyssey}, but session realignment can only be evaluated on data that span several sessions.

The third pitfall is statistical resolution. \new{With the number of trials typical of these corpora, accuracies a few points above the theoretical chance level can arise by chance alone \citep{combrisson2015}, and the smallest effect a study can reliably detect is often of the same order as the effects it reports. In other words, many studies are underpowered for the statistical tests they use. Few studies state this limit, so readers cannot distinguish between a small real effect and a chance result, nor know whether a null result rules out an effect of useful size.} The problem compounds when many models and validation schemes are tried and only the best one is reported\new{, since the best of many accuracies is biased upwards}.

\new{Recent re-analyses of public corpora show that each of these pitfalls affects published results. In widely used corpora, overt-speech positive controls were dominated by muscular activity \citep{adeika2026}, and accuracies were inflated by block designs, in which trials of the same class are recorded together, and by differences in duration or visual cue between classes \citep{tates2026}. Decoders also generalise poorly beyond the data they were trained on: most studies evaluate within subjects \citep{belfrouh2026review}, and where both are reported, nine imagined words reached up to \SI{84.5}{\percent} within subjects but only 10 to \SI{13}{\percent} on held-out subjects, against \SI{11.1}{\percent} chance \citep{vorontsova2021}. Finally, when seven decoders were evaluated on nine corpora under a common protocol with nested model selection, imagined-speech decoding within a category was mostly at chance \citep{vandyck2026}.}

\new{These re-analyses can detect the pitfalls in existing corpora, but cannot remove them: a corpus recorded in blocks, in a single session or without audio cannot be analysed as if it had been recorded otherwise. Comparing methods is also difficult, because imagined-speech decoding has no benchmark, that is, a public dataset with predefined training and test partitions and a common evaluation procedure, such as those available for motor imagery, P300 and SSVEP decoding \citep{jayaram2018,chevallier2024}.}

\new{This paper responds to these limitations with a corpus and a benchmark designed together. The corpus is, to our knowledge, the first EEG corpus of imagined and articulated speech in Moroccan Darija, and its design anticipates the three pitfalls: synchronised audio documents vocalisation and the timing of articulation, words are presented in random order within each block, and eight sessions on separate days allow decoders to be tested on sessions they have not seen. The benchmark predefines the training and test partitions, reports every accuracy next to the smallest effect the corpus can detect, selects pipelines on the training sessions only, and checks each result against temporal, spectral and electrode controls, so that a positive result can be trusted and a negative one bounded. Open code recomputes every result from the raw recordings, so that the benchmark can be reproduced and extended to new methods. Its contributions are the following.}
\begin{itemize}
\item \textbf{A corpus.} \num{3600} trials of fifteen Darija words, imagined and articulated, recorded from one native speaker over eight sessions on separate days, with 64-channel EEG, audio and event markers synchronised in a single file per session\new{, released in XDF and BIDS} (Section~\ref{sec:methods}).
\item \textbf{A technical validation} that does not depend on any decoding result: event timing, signal quality, the visual evoked response to the written cue in every session, and an audio check for vocalisation during imagined trials (Section~\ref{sec:validation}).
\item \new{\textbf{A benchmark} with predefined leave-one-session-out and sub-block partitions, balanced accuracy reported next to the detectability bound implied by sample size, and reference results for ten representations under four cross-validation schemes and two convolutional networks, reporting every configuration evaluated rather than the best one. Open code, validated on simulated recordings, recomputes every number and figure in this paper from the raw recordings with a single command (Section~\ref{sec:benchmark}, Table~\ref{tab:reference}). The reference results include cross-session decoding of articulated speech, its gain from session alignment, and the spectral signature that distinguishes imagery from articulation.}
\item \new{\textbf{An evaluation protocol}: nested pipeline selection, paired comparisons on identical trials, correction for multiple comparisons inside each family, and temporal, spectral and electrode controls on the source of the decoded information, chosen so that each covers the weakness of the others (Section~\ref{sec:peripheral}). Applied to articulated speech, it shows that electrode-subset controls cannot settle whether a signal is muscular (Section~\ref{sec:articulated}); applied to imagined speech, it separates what the corpus resolves from results that depend on pipeline selection or on peripheral electrodes (Section~\ref{sec:imagined}, Table~\ref{tab:practices}).}
\end{itemize}

\section{Methods}
\label{sec:methods}

\subsection{Participant}

One healthy adult native speaker of Moroccan Darija took part: a
right-handed woman aged 24 at the time of the recordings (Edinburgh Handedness
Inventory \citep{oldfield1971}, laterality quotient $+80$). She has
corrected-to-normal vision and wore her prescription glasses throughout all
recording sessions. She reported no history of neurological or speech disorder.
The study was approved by the Ethics Committee for Human Research of the
University of Granada (4210/CEIH/2024) and followed the Declaration of Helsinki\new{. Written} informed consent\new{, including consent to the public release of the recordings,} was obtained from the participant.

The participant was a member of the research team, as is common in deeply
sampled single-subject designs \citep{poldrack2015,vivancos2022}, and was
therefore not naive to the purpose of the study or to the planned analyses. No
analysis was preregistered; every configuration evaluated is reported, with
correction for multiple comparisons inside each family.

Eight sessions were recorded on eight separate days, at least \SI{24}{\hour}
apart.
This is a deeply sampled single-subject design rather than a cross-sectional one,
and the trade-off is deliberate. A single participant cannot support claims about
population variability, but eight sessions of the same speaker allow a test that
multi-subject corpora with one session each cannot offer, namely whether a
decoder trained on one day still works on another. Large-scale evidence points the
same way: across nine M/EEG datasets and 723 participants, word decoding improved
with the amount of data recorded per participant, which led its authors to favour
deep datasets, with few participants recorded over many sessions, over broad ones
for a fixed recording budget \citep{dascoli2025}.

\subsection{Stimuli}

The vocabulary consists of fifteen Moroccan Darija words chosen for a care-giving
context: \textit{3afak} (please), \textit{3awnni} (help me), \textit{3tini} (give
me), \textit{3yan} (tired), \textit{Ah} (yes), \textit{bghit} (I want),
\textit{dwa} (medicine), \textit{kul} (eat), \textit{lla} (no), \textit{lma}
(water), \textit{makla} (food), \textit{n3es} (sleep), \textit{shukran} (thank
you), \textit{tbib} (doctor), \textit{wqef} (stop). The words were chosen as
those a person with paralysis would most need in daily life: requests, needs,
states, and the yes/no pair that any minimal communication interface has to
support. Several of them, such as \textit{help me}, \textit{thank you},
\textit{yes} and \textit{stop}, also appear in the vocabularies of earlier
imagined-speech corpora.

Words were written in Arabizi, the Latin-script transliteration used in everyday
digital communication across Morocco, in which numerals stand for Arabic
consonants without a Latin equivalent; the digit 3 stands for the Arabic letter
\textit{ayn}, the voiced pharyngeal fricative /\textrevglotstop/, as in
\textit{3afak}. We chose Arabizi over Arabic script because it is what the
participant reads daily and because Darija has no standardised Arabic-script
orthography.

Stimuli were rendered in white Open Sans on a black background, presented full
screen at the native resolution of $1\,920 \times 1\,080$ pixels on the
presentation setup of the host laboratory \citep{valescortina2026}, a 24-inch
BenQ BL2405HT monitor with a \SI{60}{\hertz} refresh rate, viewed from
approximately \SI{60}{\centi\metre}. Sizes are
expressed as fractions of screen height, the unit used by the presentation software:
0.10 for the fixation cross, 0.12 for the word, and 0.15 for the three asterisks
serving as the go cue. PsychoPy
controlled presentation and timing \citep{peirce2019}. The word list is released
with the corpus.
Table~\ref{tab:words} gives each word in Arabizi, as shown to the participant, and
in Arabic script, with the annotations used by the structured contrasts and the representational
analysis (Section~\ref{sec:imagined}). Darija has no standard Arabic-script orthography; the
spellings follow common usage and were not shown during recording.

\begin{table}[!htbp]
\centering
\caption{The fifteen words. Arabizi as displayed during recording, a common
Arabic-script spelling, broad phonemic transcription (IPA) of the Darija
pronunciation, English meaning, and the annotations used in the analyses:
articulatory class of the first phoneme, presence of the pharyngeal
/\textrevglotstop/ anywhere in the word, and category of use. Moroccan Darija has
no vowel-length contrast, so no length is marked; /\textschwa/ is written where it
is pronounced, and emphatic consonants carry /\textsuperscript{\textrevglotstop}/.}
\label{tab:words}
\small
\begin{tabular}{lllllll}
\toprule
Arabizi & Arabic & IPA & meaning & onset & contains /\textrevglotstop/ & category \\
\midrule
\textit{3afak}   & \RL{عافاك}  & /\textrevglotstop afak/ & please     & pharyngeal & yes & politeness \\
\textit{3awnni}  & \RL{عاوني}  & /\textrevglotstop awnni/ & help me    & pharyngeal & yes & request \\
\textit{3tini}   & \RL{عطيني}  & /\textrevglotstop t\textsuperscript{\textrevglotstop}ini/ & give me    & pharyngeal & yes & request \\
\textit{3yan}    & \RL{عيان}   & /\textrevglotstop ijjan/ & tired      & pharyngeal & yes & state \\
\textit{Ah}      & \RL{آه}     & /\textglotstop ah/ & yes        & glottal    & no  & yes/no \\
\textit{bghit}   & \RL{بغيت}   & /b\textgamma it/ & I want     & plosive    & no  & request \\
\textit{dwa}     & \RL{دوا}    & /dwa/ & medicine   & plosive    & no  & object \\
\textit{kul}     & \RL{كول}    & /kul/ & eat        & plosive    & no  & action \\
\textit{lla}     & \RL{لا}     & /lla/ & no         & lateral    & no  & yes/no \\
\textit{lma}     & \RL{الما}   & /lma/ & water      & lateral    & no  & object \\
\textit{makla}   & \RL{ماكلة}  & /makla/ & food       & nasal      & no  & object \\
\textit{n3es}    & \RL{نعس}    & /n\textrevglotstop\textschwa s/ & sleep      & nasal      & yes & action \\
\textit{shukran} & \RL{شكرا}   & /\textesh ukran/ & thank you  & fricative  & no  & politeness \\
\textit{tbib}    & \RL{طبيب}   & /t\textsuperscript{\textrevglotstop}bib/ & doctor     & plosive    & no  & object \\
\textit{wqef}    & \RL{وقف}    & /wq\textschwa f/ & stop       & glide      & no  & action \\
\bottomrule
\end{tabular}
\end{table}
\subsection{Procedure}
\label{sec:procedure}
\begin{figure}[!htbp]
\centering
\figureornote{\textwidth}{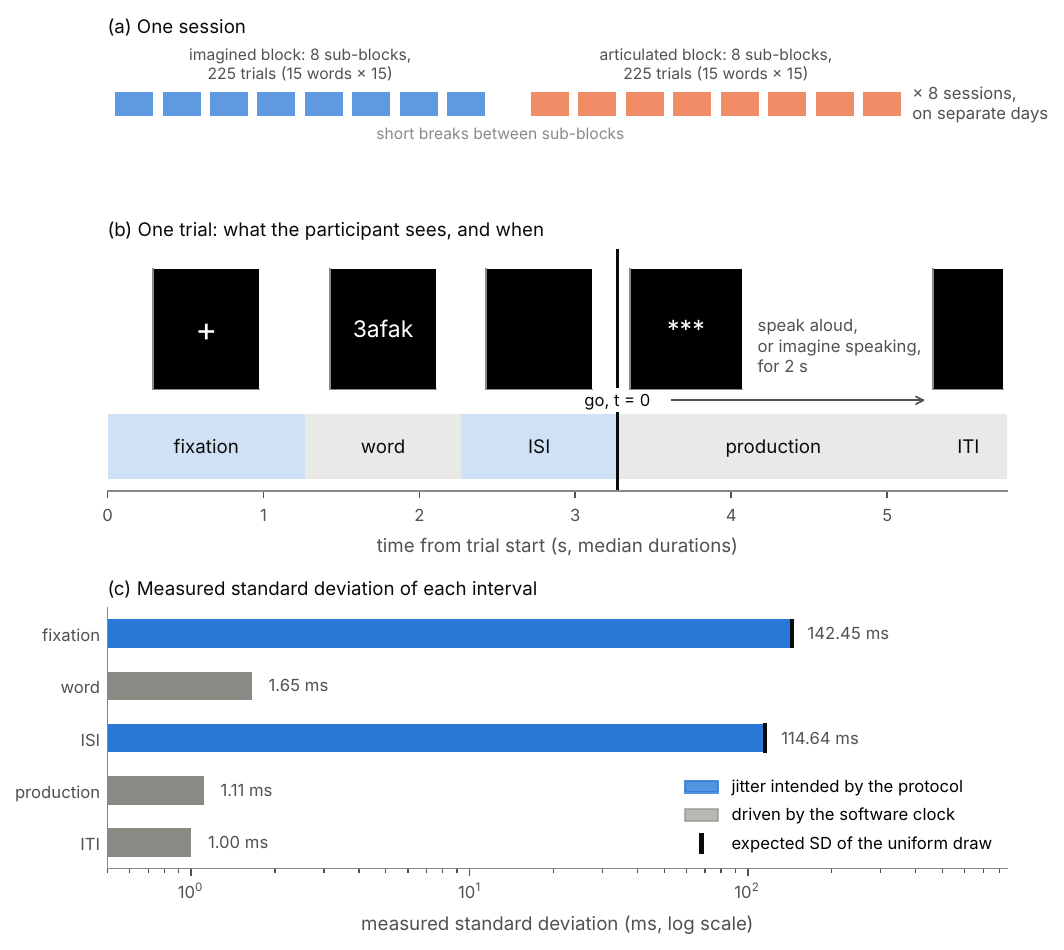}
\caption{Protocol and measured timing. (a) One session: an imagined block
followed by an articulated block, each of eight sub-blocks and 225 trials, with
short breaks between sub-blocks; eight sessions on separate days. (b) One trial,
as the participant sees it: fixation, written cue, randomised inter-stimulus
interval, go signal, \SI{2}{\second} production window, inter-trial interval,
at median durations. (c) Measured standard deviation of each interval over
\num{3600} trials, log scale. In (b) and (c), blue marks intervals with a jitter
intended by the protocol and grey marks intervals driven by the software clock;
black ticks in (c) mark the standard deviation expected from the uniform draw.
The
production window has a standard deviation of \SI{1.11}{\milli\second},
\num{0.28} samples at \SI{250}{\hertz}, while the inter-stimulus interval carries
the intended \SI{115}{\milli\second} jitter that decorrelates the cue from
production onset.}
\label{fig:protocol}
\end{figure}

Each session contained two blocks, imagined speech first and articulated speech
second (Figure~\ref{fig:protocol}a). Interleaving conditions trial by trial would have increased the risk of
articulatory carry-over into imagined trials. Each block was divided into eight
recording sub-blocks separated by short breaks, which gives a natural grouping
for cross-validation and let the participant rest.

Every word appeared fifteen times per condition per session in random order, so a
session contained 225 imagined and 225 articulated trials, and the corpus
contains \num{1800} recorded trials per condition. No trials were lost due to marker
failures: event reconstruction recovered \num{3600} complete trials from
\num{4531} to \num{4532} markers per session. After artifact rejection
(Section~\ref{sec:preprocessing}), \num{1797} imagined and \num{1796} articulated trials entered the
analyses.

A trial began with a fixation cross lasting \num{1000} to
\SI{1500}{\milli\second}. Then the word appeared for \SI{1000}{\milli\second}, and the
participant was asked to read it without preparing articulation. A blank screen
followed for a jittered interval of 800 to \SI{1200}{\milli\second}, during which
she was asked to remain still. Three asterisks then served as the go cue, and she
either spoke the word aloud or imagined producing it without movement, according
to the block. \new{The asterisks remained on screen during the production window.} The production window lasted \SI{2000}{\milli\second} and was
followed by a \SI{500}{\milli\second} inter-trial interval
(Figure~\ref{fig:protocol}b). The recording itself lasted about
\SI{45}{\minute} per session, and about \SI{1.5}{\hour} including the
preparation of the cap.

\new{Two properties of the trial timing are relevant for decoding, and both were measured from the marker stream (Table~\ref{tab:timing}, Figure~\ref{fig:protocol}c). First, because the blank interval between the written word and the go cue was drawn from a uniform distribution, the time from cue onset to the go cue varied from trial to trial (mean \SI{2.008}{\second}, standard deviation \SI{115}{\milli\second}, range 1.80 to \SI{2.21}{\second}). The evoked response to reading the word is therefore not time-locked to the go cue, so a decoder aligned to the go cue cannot exploit it as a signal of fixed latency; this jitter lies entirely before the go cue and does not affect the production window. Second, the production window had a fixed duration: from the go cue to the end of the trial, \SI{2.001}{\second} with a standard deviation of \SI{1.11}{\milli\second}, or \num{0.28} samples at \SI{250}{\hertz}. Epochs aligned to the go cue are thus aligned to within a fraction of a sample, and misalignment cannot explain the results that follow.}
The production window has the same length for every word in both conditions; how
long the participant took to imagine each word was not measured, whereas the
duration of articulated utterances varies by word.

\begin{table}[!htbp]
\centering
\caption{Measured intervals against protocol intent, over the \num{3600} trials
of the eight sessions.}
\label{tab:timing}
\begin{tabular}{lrrll}
\toprule
interval & median (s) & SD & prescribed & reading \\
\midrule
fixation        & 1.2672 & \SI{142.45}{\milli\second} & uniform 1.0--1.5\,s & intended jitter \\
cue             & 1.0004 & \SI{1.65}{\milli\second}   & fixed 1.0\,s        & software clock \\
inter-stimulus  & 1.0025 & \SI{114.64}{\milli\second} & uniform 0.8--1.2\,s & intended jitter \\
production      & 2.0010 & \SI{1.11}{\milli\second}   & fixed 2.0\,s        & software clock \\
inter-trial     & 0.5003 & \SI{1.00}{\milli\second}   & fixed 0.5\,s        & software clock \\
\bottomrule
\end{tabular}
\end{table}

\subsection{EEG and audio recording}

EEG was recorded with the 64-channel actiCAP snap and actiCHamp system (Brain
Products) \citep{valescortina2026}, with electrode placement following the
international extended 10--20 system. The ground electrode was at Fpz, and all
analyses use the common average reference (Section~\ref{sec:preprocessing}).
Six sessions were digitised at \SI{1000}{\hertz} and two, S006 and S007, at
\SI{500}{\hertz} due to a technical error. All sessions were resampled to
\SI{250}{\hertz} before analysis, below both rates, so every analysis uses the
same sampling rate.

Speech was recorded through the AudioCapture module of the Lab Streaming Layer
\citep{kothe2025} at \SI{48}{\kilo\hertz} and 16-bit resolution, with an
Audio-Technica AT2020USB-XP cardioid condenser microphone placed approximately
\SI{20}{\centi\metre} from the mouth and a pop filter \SI{3}{\centi\metre} from
the microphone. Markers were sent from the stimulus computer and recorded with the
EEG and audio on a second computer; the EEG, audio and marker streams were
synchronised through LSL, correcting the offset between the two clocks with the
clock-offset measurements that LSL stores in each file, and written to one XDF
file per session with LabRecorder, and the EEG was monitored
online with the BrainVision LSL Viewer. Recordings took place at the Mind, Brain
and Behavior Research Center (CIMCYC), University of Granada, in a
sound-attenuated, dimly lit room.

\subsection{Recorded data}

The corpus consists of eight XDF files, one per session. Each file holds three
synchronised streams: the 64-channel EEG stream from the actiCHamp amplifier, the
audio stream at \SI{48}{\kilo\hertz}, and a marker stream
(\texttt{DarijaSpeechMarkers}). Markers delimit every phase of every trial,
named \texttt{\{condition\}\_\{phase\}\_start} and \texttt{\_end}, with the word
appended to the cue and production markers (for example
\texttt{imagined\_start:3afak}), together with block and break markers from which
the recording sub-blocks are reconstructed, so every trial can be rebuilt from
the markers of its file alone.

\begin{figure}[!htbp]
\centering
\figureornote{\textwidth}{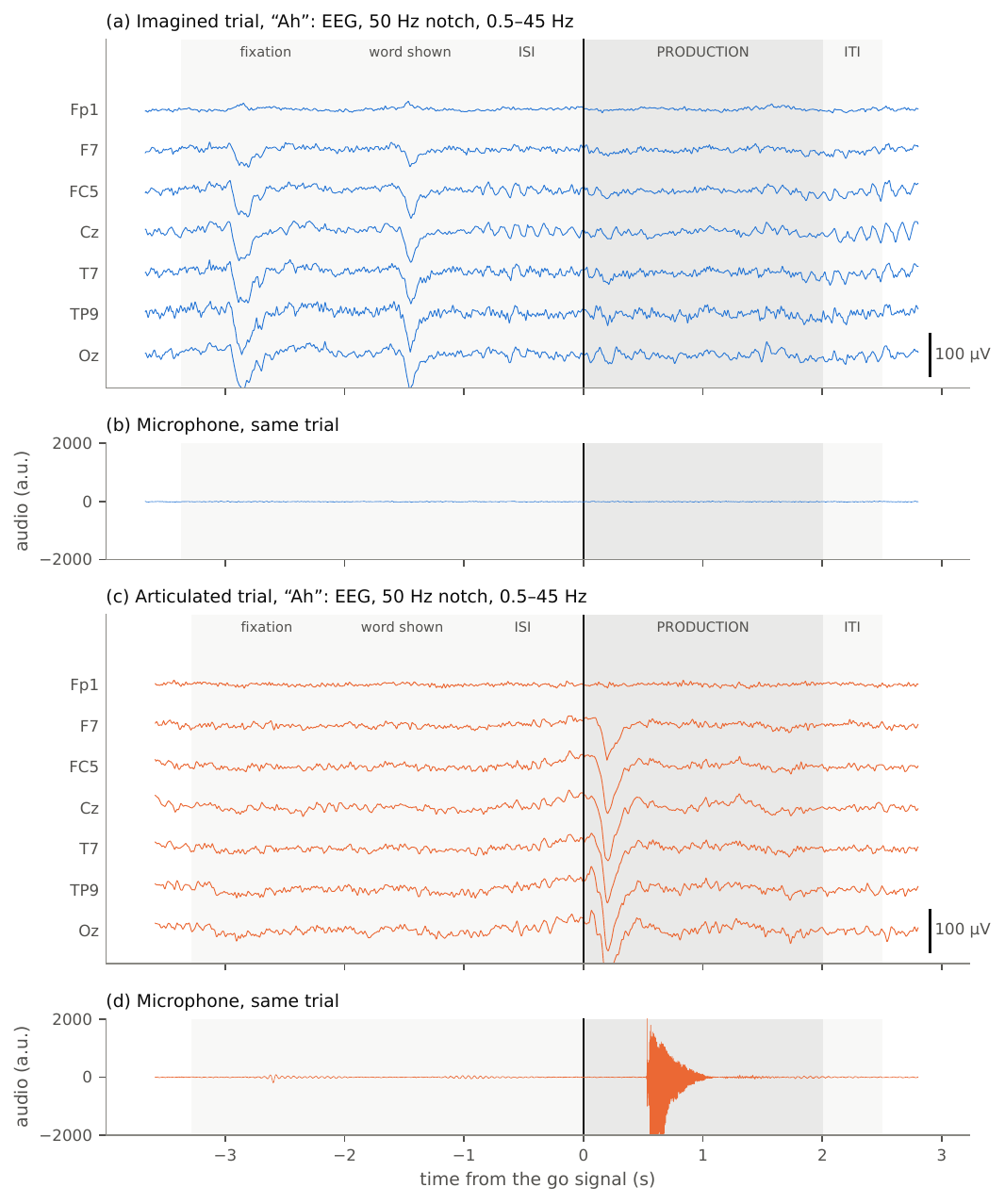}
\caption{Example recordings from session S003, word \textit{Ah}: the first
imagined (a, b) and the first articulated (c, d) trial of the word. (a, c) EEG at
seven electrodes, on the same scale, positive up, filtered as for decoding (\SI{50}{\hertz} notch, 0.5--\SI{45}{\hertz}), recording reference; the
phases of the trial are shaded, the production window in darker grey, and the
vertical line marks the go signal. (b, d) Microphone signal of the same trial,
on the same scale in both conditions.}
\label{fig:example}
\end{figure}

The eight XDF files and the word list are deposited on
the Open Science Framework (OSF),
with a copy of the recordings in the Brain Imaging Data Structure (BIDS), written
with MNE-BIDS at the recorded sampling rate, without filtering or resampling, and
with each marker on the sample the analyses use (\url{https://osf.io/2n7f9})\new{, released under a CC BY 4.0 licence}.
Each session is stored in its own OSF component, and downloading all components
into one folder restores the complete BIDS dataset; the deposit will be made
public, with a DOI, on acceptance.
\new{The participant gave explicit written consent to the public release of the unprocessed audio, so the released files are those analysed here.}
Figure~\ref{fig:example} shows one imagined and one articulated trial of the same
word as they appear in the files: the EEG at seven electrodes and the microphone
signal, with the phases of the trial.

\subsection{Preprocessing}
\label{sec:preprocessing}

All filtering was applied to the continuous recording, before epoching and never
per epoch: filtering short segments independently leaves edge transients that a
classifier can pick up. Three filtering branches were used, each for its own
purpose.
\begin{itemize}
\item \emph{Decoding.} Line noise was removed with zero-phase IIR notch filters
(quality factor 30) at \SI{50}{\hertz} and its harmonics below 0.45 times the
sampling rate, followed by a fourth-order zero-phase Butterworth band-pass of
\num{0.5}--\SI{45}{\hertz}; the notch is needed even with this band-pass, since a
fourth-order low-pass at \SI{45}{\hertz} attenuates \SI{50}{\hertz} by only
about \SI{10}{\deci\bel}. The band was limited to \SI{45}{\hertz} to stay below line noise and to limit the contribution of muscle activity, which dominates scalp EEG at higher frequencies \citep{goncharova2003,muthukumaraswamy2013}; activity from 55 to \SI{95}{\hertz} was analysed separately, as a muscle control (high-frequency branch below). Epochs ran from \num{-0.5} to \SI{2.0}{\second}
around the go signal and were resampled to \SI{250}{\hertz}; each epoch was
then linearly detrended and re-referenced to the common average of the 64
channels. Every decoding
result uses this branch, except the decoding of muscle activity in the
high-frequency control.
\item \emph{Evoked responses.} The same notch filters followed by a
\num{0.5}--\SI{30}{\hertz} band-pass (Figure~\ref{fig:validation}b).
\item \emph{High-frequency controls.} A notch at \SI{50}{\hertz} followed by a
fourth-order zero-phase Butterworth band-pass of 55--\SI{95}{\hertz}, common
average reference, and the Hilbert envelope; power was expressed in decibels
relative to the \SI{500}{\milli\second} before the go signal. The \SI{100}{\hertz} harmonic lies outside this band, where the zero-phase band-pass attenuates it by about \SI{15}{\deci\bel}; residual line noise is stationary and the same for every word, so it can dilute the changes measured relative to the baseline but cannot create them or carry word information. This branch serves
only to measure and decode muscle activity (Section~\ref{sec:imagined}); it is never used for the main decoding.
Its power in four \SI{500}{\milli\second} windows after the go signal, at every
electrode or over the jaw ring (the ten electrodes nearest the jaw muscles, FT7,
FT8, FT9, FT10, T7, T8, TP7, TP8, TP9 and TP10), was decoded on its own with
shrinkage LDA.
\end{itemize}
The spectra of Figure~\ref{fig:validation}a are computed on
the unfiltered continuous signal, so that line noise can be measured.

A trial was rejected when more than \SI{15}{\percent} of its channels exceeded \SI{150}{\micro\volt} peak to peak, rather than when a single channel did, or when its median peak-to-peak amplitude exceeded the session median by more than six median absolute deviations. On a 64-channel montage
with visual fixation, requiring all 64 channels to stay inside bounds for
\SI{2.5}{\second} rejects almost every usable trial. Median peak-to-peak
amplitude ran from \num{25.0} to \SI{49.6}{\micro\volt} across sessions. We kept
\num{3593} of \num{3600} epochs, rejecting \SI{0.2}{\percent}, which left
\num{1797} imagined and \num{1796} articulated trials, roughly \num{120} per
word.

We built two archives, identical except for ocular artifact removal, so that the
contribution of that step could be measured instead of assumed. Ocular components
were picked by their share of frontal weight, without using trial labels, at a
threshold set as a multiple of the uniform share (\num{0.586} against a uniform
\num{0.234}). Between zero and three components were removed per session.

\subsection{Decoding pipelines}
\label{sec:pipelines}

\paragraph{Input.} Unless stated otherwise, every decoder used the production window, from 0 to \SI{2}{\second} after the go signal, as shown in Figure~\ref{fig:protocol}b. Covariance matrices were projected onto the leading eigenvectors of the mean covariance pooled across sessions before anything else, 32 components unless stated otherwise; the rank was one of the choices offered to the nested selection, and a sweep from 8 to 64 components measured its effect. Like session compensation, this projection is unsupervised and transductive: the mean covariance is computed once, before cross-validation, and includes the trials of the test session, but never their labels.

\new{\paragraph{Session compensation.} Where indicated, one of two unsupervised compensations reduced the differences between sessions before classification.} Riemannian recentring whitened the covariances of each session with their geometric mean \citep{zanini2018}, which removes the session-specific shift to which the affine-invariant metric is otherwise sensitive. Euclidean alignment \citep{he2020} whitened each session by the arithmetic mean of its trial covariances before any representation was computed; it was applied to the 32 rank-reduced components, before the filter bank. Both were compared with no compensation on the same trials, for four models. \new{Neither uses labels, but both use every trial of the test session and are therefore transductive; an online system would estimate the session mean from a few calibration trials.}

\paragraph{Classical pipelines.} \new{We evaluated ten pipelines that combine a representation with a linear classifier}: per-band log power in four bands (1--8, 8--14, 14--26 and 26--\SI{40}{\hertz}, also used by the filter-bank pipelines) with linear discriminant analysis or $L_2$ logistic regression; multiclass one-versus-rest common spatial patterns; minimum distance to the Riemannian mean; tangent-space projection of spatial covariances or of filter-bank covariances, each with $L_2$ logistic regression or shrinkage LDA; tangent-space projection of time-delay-embedded covariances with $L_2$ logistic regression; and xDAWN supervised spatial filtering with class-prototype augmentation \citep{rivet2009,barachant2014}, followed by tangent-space projection and shrinkage LDA. The Riemannian machinery follows Barachant et~al.~\cite{barachant2012}. These methods treat the spatial covariance matrix of each trial as a point on the manifold of symmetric positive-definite matrices and measure distances along it; they are among the most accurate and robust classifiers for EEG \citep{congedo2017,yger2017,lotte2018}, and because the affine-invariant metric is unchanged by a linear mixing of the channels, they suit recordings in which electrode contact and impedance vary between sessions. Representations that do not use this geometry (band power, common spatial patterns) were evaluated on the same trials for comparison. Shrinkage LDA used the Ledoit--Wolf estimate of the shrinkage; logistic regression had an $L_2$ penalty with $C = 0.1$ for band power and spatial covariances, 0.05 for filter-bank covariances and 0.02 for time-delay-embedded covariances, which have more tangent-space dimensions; common spatial patterns kept the two filters at each end of the spectrum of every one-versus-rest problem, and xDAWN two filters per class; time-delay embedding, in the 1--\SI{8}{\hertz} band, stacked three copies of the signal eight samples (\SI{32}{\milli\second}) apart.

\new{\paragraph{Convolutional networks.} Two convolutional networks completed the benchmark as deep-learning references:} EEGNet-8,2 \citep{lawhern2018} and ShallowConvNet \citep{schirrmeister2017}. They were trained on the 64 channels, standardised per session without labels, on random \SI{1}{\second} crops of the \SI{2}{\second} window\new{, which multiplies the number of training examples and makes the networks robust to the latency of an event within the window \citep{schirrmeister2017}. At test, the predicted probabilities of eleven \SI{1}{\second} crops starting every \SI{100}{\milli\second} across the window were averaged into one decision per trial.} Early stopping used a training session held out from the fit, never the test session, and each network was compared with the fixed configuration on the same trials. Their architectures and learning rates were those of the original publications and reference implementations, not tuned on this corpus, so their accuracy is a reference rather than an upper bound.

\subsection{Cross-validation and statistics}
\label{sec:stats}

\begin{newtext}
\paragraph{Cross-validation.} Four schemes were used, which differ in how far, in time, the test trials are from the training trials. In leave-one-session-out, the main scheme of the benchmark, each of the eight sessions is held out in turn, so that every result measures generalisation to a recording day the decoder has not seen. The within-session scheme removes the change of day: each session is split into five contiguous chronological blocks of 45 trials, each held out in turn. The pooled blocked scheme splits every session into the same five blocks and holds out the $k$-th block of all sessions at once, so that the decoder is trained on every session. Sub-block grouping orders the 64 recording sub-blocks of a condition (eight per session; Section~\ref{sec:procedure}) by recording time and holds out five groups of 12 or 13 consecutive sub-blocks in turn, so that each test fold spans one or two sessions. No scheme assigns trials to folds at random: neighbouring trials share slowly varying recording conditions, such as electrode impedance, cap position or alertness, so a random split would place nearly identical trials in the training and test sets and inflate accuracy \citep{porbadnigk2009}.

\paragraph{Metric and contrasts.} Performance is reported as balanced accuracy, the mean over classes of the proportion of correctly classified trials, whose chance level is $1/k$ for $k$ classes whatever their sizes; raw accuracy, in contrast, rewards a classifier that always predicts the most frequent class. Besides word identity ($k = 15$), a structured-contrast grid grouped the words by the annotations of Table~\ref{tab:words}: onset class ($k = 7$), pharyngeal presence (2), category of use (6), and yes against no (\textit{Ah} against \textit{lla}). Each of the five contrasts was evaluated under 44 configurations. Since trial rejection left the words slightly unbalanced and the coarser contrasts group different numbers of words, the majority-class rate is reported next to the balanced chance level.

\paragraph{Nested selection.} The headline imagined result was obtained by nested selection \citep{varma2006,cawley2010}: in each leave-one-session-out fold, an inner leave-one-session-out on the training sessions chose one of 36 pipelines, which was then scored once on the held-out session. The 36 pipelines, all with tangent-space projection and shrinkage LDA, crossed ocular correction (with or without), the filter bank (the four bands of Section~\ref{sec:pipelines}; five physiological bands, 0.5--4, 4--8, 8--13, 13--30 and 30--\SI{45}{\hertz}; or a single 0.5--\SI{45}{\hertz} band), the rank (8, 16 or 32 components) and per-session recentring (with or without).

\paragraph{Significance.} $p$ values came from permuting labels within session, which preserves the grouping of trials (\num{5000} permutations; \num{2000} for the ERD/ERS maps and \num{1000} for time-resolved decoding), with Holm correction inside each family; the mean of every null distribution is reported and has to be close to chance or zero. Two configurations evaluated on the same trials were compared by a paired permutation test that exchanges per-trial predictions, reported as the difference in balanced accuracy, in percentage points, with its $p$ value. Wilson intervals ignore the grouping of trials and are given for scale only. Every configuration evaluated is listed in the result files (Data availability).

\paragraph{Transfer between conditions.} Decoders trained on articulated trials were tested on imagined trials of the held-out or the same session; the reverse direction was tested too, and articulated trials were also added to the imagined training set. Each scheme was run with and without recentring per session and condition, and compared with imagined-to-imagined decoding on the same test trials. To bound a muscular or visual origin, each was repeated without the ten jaw-ring electrodes, without the eight occipital electrodes (O1, O2, Oz, PO3, PO4, PO7, PO8 and POz) or without both (common average reference recomputed), and below \SI{26}{\hertz}. \new{For the best configuration, the decrease relative to the full montage was tested by paired permutation on the same test trials, with Holm correction over the three reduced montages.}

\paragraph{Time-resolved decoding.} To test whether the \SI{2}{\second} window dilutes a brief event, the decoder (tangent space of the window covariance with shrinkage LDA, with and without recentring) was applied to \SI{250}{\milli\second} windows sliding by \SI{50}{\milli\second} from $-0.5$ to \SI{2}{\second} around the go signal. The windows were tested together by temporal cluster permutation \citep{maris2007}, with one label permutation shared by all windows and each window's 95th null percentile as cluster-forming threshold.

\paragraph{Spectral changes.} Event-related desynchronisation and synchronisation \citep{pfurtscheller1999} were measured on trials without a blink in the production window, as multitaper power in theta, mu, beta and low gamma (4--8, 8--13, 13--30 and 30--\SI{45}{\hertz}) in three \SI{500}{\milli\second} segments from 0.4 to \SI{1.9}{\second} after the go signal, in decibels relative to the \SI{500}{\milli\second} before it. Baseline and segments have the same length, so the change has zero expectation under the null. Each map was tested by spatial cluster permutation over neighbouring electrodes \citep{maris2007}. \new{Lateralisation of the mu change was tested on the difference between left (C3, C5, CP1, CP3) and right (C4, C6, CP2, CP4) central electrodes, by sign-flip permutation across trials (\num{10000} permutations).}

\paragraph{Representational similarity.} Dissimilarities between words were cross-validated Mahalanobis (crossnobis) distances, whose expectation is zero under the null \citep{walther2016}. Their correlation with each model was tested by Mantel permutation of word order, and the mean dissimilarity against its own null distribution, with labels permuted within session and the noise covariance re-estimated for each of 200 permutations.
\end{newtext}

\subsection{Statistical resolution}
\label{sec:resolution}

With \num{1797} imagined trials and fifteen equiprobable classes, chance balanced
accuracy is \SI{6.67}{\percent}. Under the null hypothesis the recall of each
class has variance $\frac{1}{k}(1-\frac{1}{k})/n_c$, with $k$ classes and $n_c$
trials in class $c$, so balanced accuracy, their mean, has standard error
$\sigma_0 = \frac{1}{k}\sqrt{\frac{1}{k}(1-\frac{1}{k})\sum_c 1/n_c}$. With a
one-sided $\alpha = 0.05$ and the normal approximation, the smallest true balanced
accuracy detected with power $1-\beta$ is $\frac{1}{k} + (z_{1-\alpha} +
z_{1-\beta})\,\sigma_0$. This gives \SI{7.63}{\percent} at \SI{50}{\percent}
power, the accuracy that just reaches significance, and \SI{8.13}{\percent} and
\SI{8.60}{\percent} at 80 and \SI{95}{\percent} power, respectively. These bounds follow from the
class counts alone and apply to every method below; an accuracy between them is
an effect at the resolution limit of this corpus. They treat trials as
independent, so they are optimistic relative to the session-grouped permutation
tests that decide significance: they state the resolution of the corpus, they do
not test any result.

\begin{newtext}
\subsection{Benchmark definition}
\label{sec:benchmark}

The benchmark turns the procedures above into a protocol that other groups can follow, so that their results are comparable with those reported here. Decoders are evaluated on the leave-one-session-out and sub-block partitions of Section~\ref{sec:stats}, released with the code as \texttt{benchmark/partitions.csv}, and each balanced accuracy is reported with the detectability bound of the corpus (Section~\ref{sec:resolution}). Pipelines are selected within the training sessions only, by nested selection, or every configuration evaluated is reported. A result is considered robust only if it also passes the three checks of Table~\ref{tab:practices}: no word information before the go signal, survival of restriction below \SI{26}{\hertz}, and independence from the jaw-ring and occipital electrodes. Table~\ref{tab:reference} gives the reference results against which new methods can be compared.
\end{newtext}

\section{Results}

\new{The results follow the questions the corpus and the benchmark are meant to answer. Section~\ref{sec:validation} checks the quality of the recording independently of any decoding. Section~\ref{sec:reference} gives the reference results of the benchmark for every pipeline. Section~\ref{sec:articulated} examines how well articulated speech is decoded and where the decoded information comes from, and Section~\ref{sec:imagined} asks whether imagined speech can be decoded, checking each apparently positive result against the controls of the benchmark.}

\subsection{Is the recording of good quality?}
\label{sec:validation}

\new{The checks below assess the recording itself, without reference to any decoding result.}

\paragraph{\new{Timing and synchronisation.}} All \num{3600} trials were reconstructed from the marker stream. The interval that sets epoch alignment, from the go cue to the end of the production window, had a standard deviation of \SI{1.11}{\milli\second} across trials, and the cue-to-go jitter matched the uniform draw prescribed by the protocol (Table~\ref{tab:timing}, Figure~\ref{fig:protocol}). The clock offset between the stimulus computer and the recording computer drifted by 62 to \SI{70}{\milli\second} over a session; after correction, the stable latencies of the visual evoked response confirm the alignment. No EEG sample was lost in any session.

\begin{figure}[!htbp]
\centering
\figureornote{\textwidth}{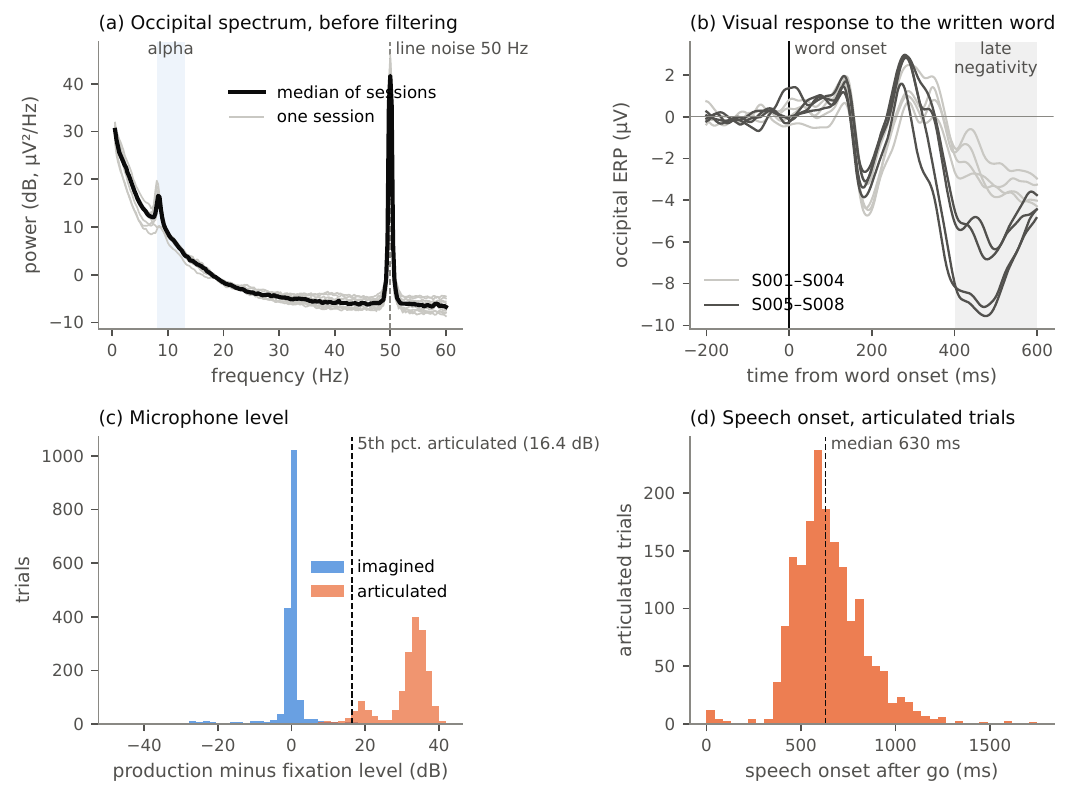}
\caption{Technical validation, independent of any decoding. (a) Occipital power
spectrum before filtering, one grey line per session and their median in black;
the shaded band marks alpha (8--\SI{13}{\hertz}) and the \SI{50}{\hertz} peak is
line noise. (b) Occipital response to the written word, one line per session
(light grey S001--S004, dark grey S005--S008), with the same P100 latency in
all sessions; the shaded window after \SI{400}{\milli\second}, labelled late
negativity, is dominated by blinks.
(c) Microphone level in the production window relative to fixation; the dashed
line marks the 5th percentile of articulated trials (\SI{16.4}{\deci\bel}) and the
smaller articulated mode is S002. (d) Acoustic onset of articulated speech after
the go cue; dashed line, median (\SI{630}{\milli\second}).}
\label{fig:validation}
\end{figure}

\paragraph{\new{Signal quality and trial retention.}} Every session showed an occipital alpha peak (Figure~\ref{fig:validation}a), and line noise, 37 to \SI{53}{\deci\bel} above its spectral neighbourhood, was removed by the notch filter. No channel was flat. On the unfiltered signal, the channels whose broadband power departed from the montage median were the frontopolar and anterior frontal electrodes. Some neighbouring frontal and left parietal electrodes were almost identical ($r > 0.995$), which may reflect gel bridges or activity shared by neighbouring electrodes. Blinks, at 18.6 to 30.9 per minute, were rare in the imagined production window (1.8 to \SI{12.4}{\percent} of trials) except in S006 and S007 (40.4 and \SI{30.7}{\percent}), frequent in articulated production, and did not depend on the word in either condition (imagined $\chi^2(14) = 12.9$, $p = 0.54$; articulated $\chi^2(14) = 13.3$, $p = 0.51$). Rejection removed 7 of \num{3600} epochs (\SI{0.2}{\percent}), and the median peak-to-peak amplitude stayed within 25.0 to \SI{49.6}{\micro\volt} in every session (Section~\ref{sec:preprocessing}). No session was lost or degraded enough to stand apart from the others.

\paragraph{Visual evoked response.} The appearance of the written word evoked an occipital P100 (P1) \citep{dirusso2002,luck2014} at 129 to \SI{138}{\milli\second} in all eight sessions (Figure~\ref{fig:validation}b). Its global field power peaked at 5.2 to 12.1 times the baseline level; averages of odd and even trials correlated at $r = 0.89$ to $0.99$ within each session, and the session averages correlated at 0.83 on average. A P100 latency that stays within \SI{9}{\milli\second} over eight recording days confirms the marker alignment independently of the production window.

\paragraph{Audio.} Relative to the same trial's fixation, the microphone level in the production window rose by a median of \SI{33.3}{\deci\bel} in articulated trials and \SI{0.0}{\deci\bel} in imagined trials (Figure~\ref{fig:validation}c); the articulated rise was smaller in S002 (\SI{18.9}{\deci\bel}), a session in which the participant had a cold. Twenty-six of \num{1800} imagined trials (\SI{1.4}{\percent}) rose above the 5th percentile of articulated trials (\SI{16.4}{\deci\bel}), most with a spectral content far below that of speech, so overt vocalisation in the imagined block was rare. Speech was detected after the go cue in \num{1781} of \num{1800} articulated trials, with a median acoustic onset of \SI{630}{\milli\second} (interquartile range 530 to \SI{750}{\milli\second}; Figure~\ref{fig:validation}d), an upper bound on when muscle activity enters the articulated epochs; the pre-production window of the temporal control (Section~\ref{sec:peripheral}) ends at the go cue.

\begin{newtext}
\subsection{Reference results}
\label{sec:reference}

Table~\ref{tab:reference} gives the reference results of the benchmark for every model, across sessions and without session compensation. Articulated speech is decoded well above chance by every model, best by xDAWN and the two convolutional networks; imagined speech stays at the resolution limit of the corpus for every model. The following sections examine each condition and the origin of the decoded information.

\begin{table}[!htbp]
\centering
\caption{Reference results of the benchmark: balanced accuracy (\%) on fifteen words, leave-one-session-out, without session compensation (chance 6.67; for imagined speech, significance threshold 7.63 and detectability at \SI{80}{\percent} power 8.13). Results with session compensation and under the other cross-validation schemes are listed in the result files (Data availability).}
\label{tab:reference}
\small
\begin{tabular}{llrr}
\toprule
representation & classifier & articulated & imagined \\
\midrule
band power              & shrinkage LDA       & 14.4       & 7.23 \\
band power              & logistic regression & 12.9       & 7.23 \\
CSP, one versus rest    & shrinkage LDA       & 18.0       & 7.40 \\
covariance              & MDM                 & 14.5       & 6.73 \\
TS covariance           & logistic regression & 14.5       & 6.29 \\
TS covariance           & shrinkage LDA       & 16.3       & 6.62 \\
TS filter bank          & logistic regression & 13.5       & 6.90 \\
TS filter bank          & shrinkage LDA       & 13.7       & 8.02 \\
TS time-delay embedding & logistic regression & 15.9       & 6.79 \\
xDAWN + TS              & shrinkage LDA       & 30.5       & 8.01 \\
EEGNet-8,2              & ---                 & 30.7       & 6.90 \\
ShallowConvNet          & ---                 & 29.5       & 6.68 \\
\midrule
nested selection (36 pipelines) & TS + shrinkage LDA & ---  & 7.62 \\
\bottomrule
\end{tabular}

\end{table}
\end{newtext}

\subsection{How well is articulated speech decoded, and from where?}
\label{sec:articulated}
\label{sec:peripheral}

\begin{figure}[!htbp]
\centering
\figureornote{\textwidth}{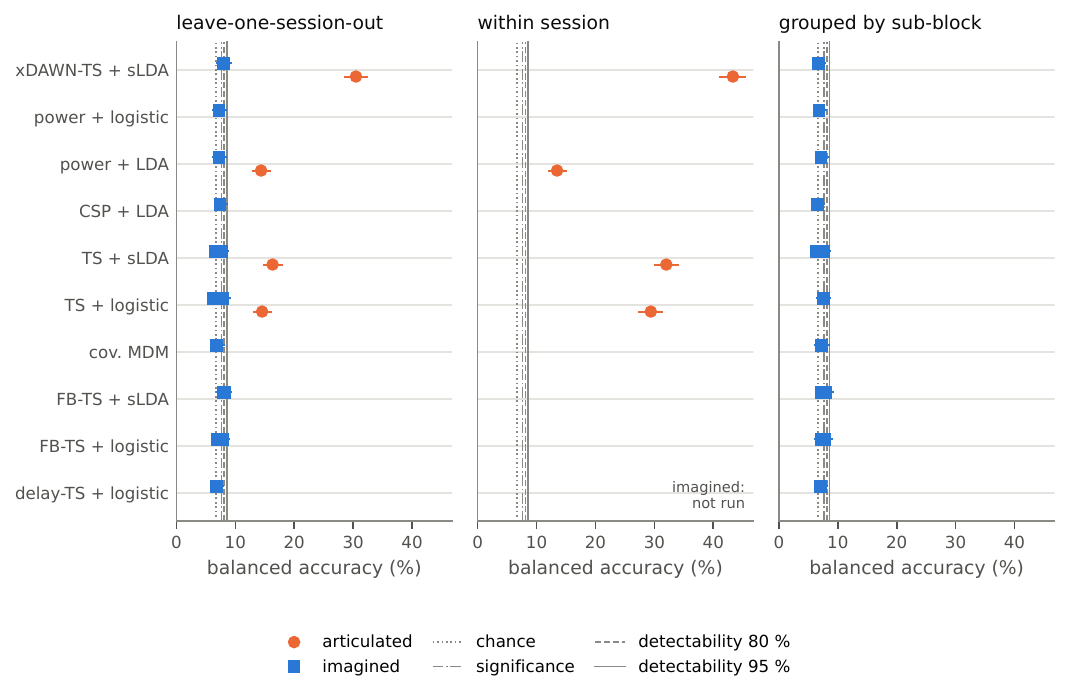}
\caption{Balanced accuracy on fifteen classes for both conditions and ten
representations under three cross-validation schemes. The imagined benchmark was
not run within session, since its question is generalisation across sessions and
sub-blocks; in the structured-contrast grid, the best within-session
fifteen-word configuration reached \SI{8.29}{\percent} ($p = 0.003$,
$p_{\text{Holm}} = 0.14$). Each point is one configuration; error bars are
\SI{95}{\percent} Wilson intervals, given for scale only. Vertical lines: chance
(\SI{6.67}{\percent}), significance threshold (\SI{7.63}{\percent}) and
detectability at 80 and \SI{95}{\percent} power (8.13 and \SI{8.60}{\percent}).
Articulated speech clears every line under every model; imagined speech sits at
the bounds, and no representation separates from the others. TS, tangent space;
FB, filter bank; sLDA, shrinkage linear discriminant analysis; MDM, minimum
distance to the Riemannian mean.}
\label{fig:main}
\end{figure}

\new{All models decoded articulated speech well above chance (Figure~\ref{fig:main}). The best configuration reached \SI{30.5}{\percent} across sessions and \SI{43.3}{\percent} within session, against a chance level of \SI{6.67}{\percent}. Articulated speech therefore serves as a positive control: it shows that the analysis pipeline can extract word information when it is present, so that a weak result for imagined speech cannot be attributed to a failure of the pipeline itself.}

Where the information comes from is a separate question. In the
\SI{500}{\milli\second} window before the go signal, none of eight configurations
reached the detectability bound in either condition (best imagined
\SI{7.74}{\percent}, $p = 0.032$, $p_{\text{Holm}} = 0.13$; best articulated
\SI{7.46}{\percent}, $p = 0.10$, $p_{\text{Holm}} = 0.40$), whereas the same four articulated
configurations reached 14.5 to \SI{43.3}{\percent} during production: what is
decoded in articulated speech is concurrent with production. This temporal control cannot separate muscle activity
from cortical motor activity, since both occur only during production; it rules
out a preparatory or orthographic source, and a null result is an absence of
evidence at the resolution of the corpus.

\begin{figure}[!htbp]
\centering
\figureornote{\textwidth}{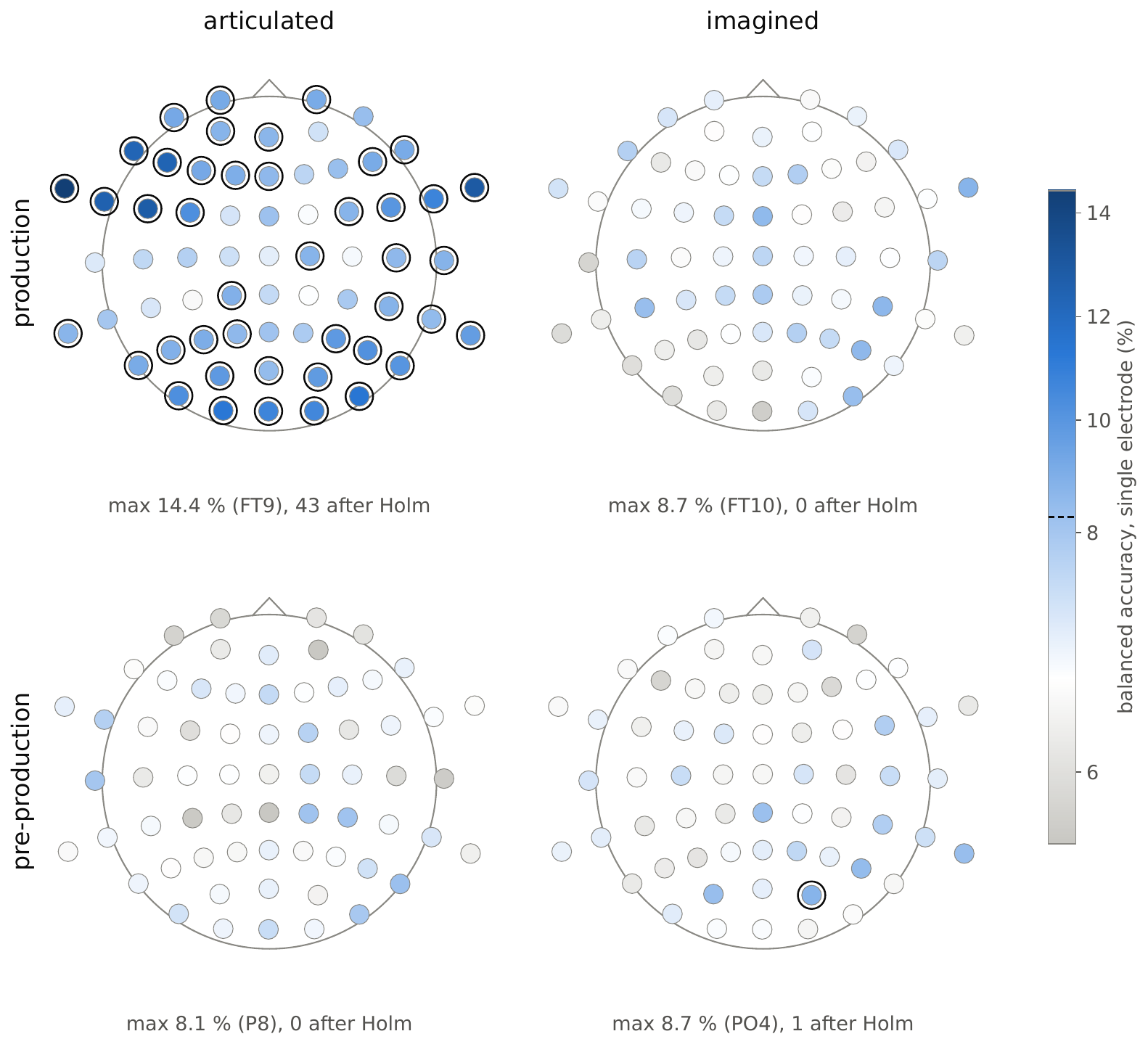}
\caption{Single-electrode decoding of the fifteen words. Each circle is one
electrode, coloured by the balanced accuracy of a decoder trained on that
electrode alone (power in four bands and four time windows,
leave-one-session-out), on one scale for all maps centred on the detectability
bound (dashed line on the colour bar): blue above, grey below. Circled electrodes
survive Holm correction within their map; jaw-ring and mastoid electrodes lie
below the ear line, outside the head outline. Columns: articulated and imagined
speech; rows: production window (top) and the \SI{500}{\milli\second} before the
go signal (bottom).}
\label{fig:topo}
\end{figure}

Decoding each electrode on its own (Figure~\ref{fig:topo}), articulated speech is
readable from most of the scalp: 43 of 64 single electrodes survive Holm
correction, with the maximum at FT9 (\SI{14.4}{\percent}), the site most exposed
to jaw muscle, and the eight occipital electrodes, taken as a montage, decode it
at 8.8 to \SI{12.0}{\percent} (all $p_{\text{Holm}} = 0.005$). Before production, no electrode decodes articulated
speech. A signal that reaches almost every electrode, peaks over the jaw and
appears only with production is consistent with a large peripheral
contribution, but a diffuse map is also what volume conduction of a
left-dominant cortical motor network would produce, and without
electromyography these readings cannot be separated. With classifier and montage
held constant, supervised spatial filtering (xDAWN) added 14.1 points to
articulated decoding on the full montage ($p_{\text{Holm}} = 0.002$) and a non-significant 1.4 points to imagined decoding (paired $p = 0.11$,
$p_{\text{Holm}} = 1.0$).

\subsection{Can imagined speech be decoded?}
\label{sec:imagined}

\begin{figure}[!htbp]
\centering
\figureornote{\textwidth}{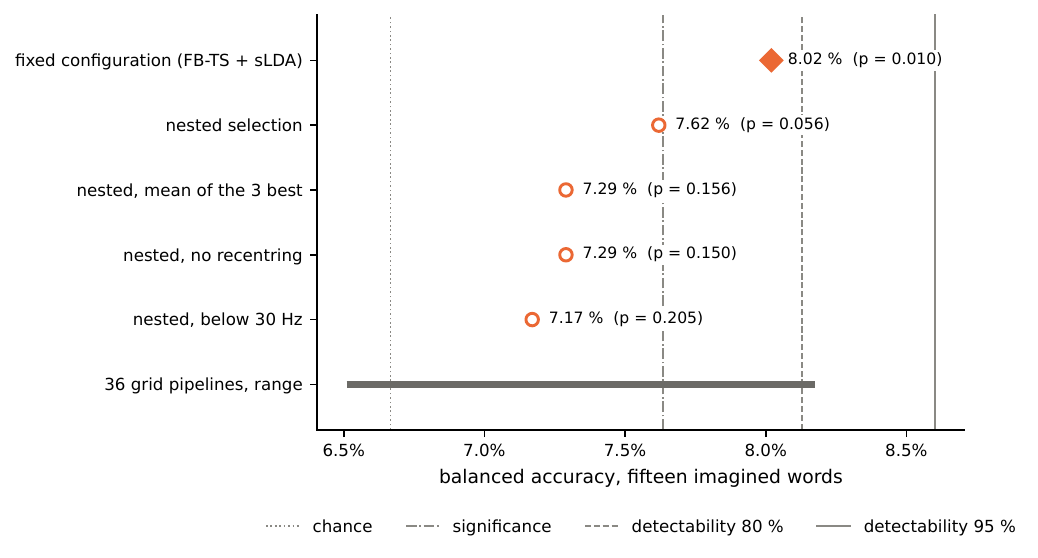}
\caption{Robustness of the imagined-speech result to the choice of pipeline
(fifteen words, \num{1797} trials). Diamond: the fixed configuration without
recentring. Circles: pipelines chosen among 36 candidates by nested
leave-one-session-out cross-validation inside the training sessions, and three
variants of that selection; filled when $p < 0.05$. Bar: range of the 36
pipelines on the test sessions, for transparency only. Vertical lines as in
Figure~\ref{fig:main}. The nested estimate does not reach significance, and
every variant is lower.}
\label{fig:robustness}
\end{figure}

\new{Under nested selection (Section~\ref{sec:stats}), imagined speech was decoded with a balanced accuracy of \SI{7.62}{\percent} ($p = 0.056$), against a chance level of \SI{6.67}{\percent}. This value lies just below the significance threshold (\SI{7.63}{\percent}) and below the detectability bound at \SI{80}{\percent} power (\SI{8.13}{\percent}; Section~\ref{sec:resolution} and Figure~\ref{fig:robustness}). Since the pipeline is chosen on the training sessions only, this estimate is not inflated by selection, and it is therefore taken as the main result for imagined speech. Variants of the selection procedure yielded lower and non-significant accuracies: \SI{7.29}{\percent} when the search was restricted to pipelines without per-session recentring, \SI{7.29}{\percent} when the three best pipelines were averaged, and \SI{7.17}{\percent} when the search was restricted to frequencies below \SI{30}{\hertz}. None of these variants differed from the fixed configuration evaluated on the same trials (0.4 to 0.8 points below it, paired $p$ values $\geq 0.27$). The number of retained components also affected accuracy: under leave-one-session-out, accuracy decreased from \SI{8.02}{\percent} at 32 components to \SI{7.29}{\percent} at full rank, whereas under sub-block grouping it was highest at 8 components (\SI{8.35}{\percent}), which indicates that rank reduction acts as a form of regularisation.}

\new{For comparison, the best of the 32 configurations of the fixed benchmark reached \SI{8.18}{\percent} (filter-bank tangent space with shrinkage LDA and per-session recentring; uncorrected permutation $p = 0.006$), and \SI{8.02}{\percent} without recentring. Because this configuration was identified on the test sessions, its accuracy is an optimistic estimate, and no configuration survived Holm correction within the family searched ($p_{\text{Holm}} = 0.19$ for the best configuration). Nor could the pipelines be distinguished from one another: none of the \num{148} paired comparisons on identical trials survived correction (differences of at most 1.7 points; smallest $p_{\text{Holm}} = 0.17$), so the differences between methods cannot be resolved at this sample size.}

\new{Three controls examined the origin of the information underlying the imagined result. First, excluding the \num{308} trials with a sound or a blink in the production window reduced the accuracy of the configuration without recentring from 8.02 to \SI{7.04}{\percent}. Excluding the same number of randomly chosen trials per session produced a similar reduction (\SI{7.00}{\percent} on average; 6.62 to \SI{7.38}{\percent} over five draws), which indicates that the excluded trials did not carry the effect and that the decrease reflects the loss of about one sixth of the data. Second, activity above \SI{55}{\hertz}, dominated by muscle, carried no word information in imagined trials when decoded on its own (6.1 to \SI{7.1}{\percent}, $p \geq 0.21$), whereas it did in articulated trials (14.3 to \SI{17.2}{\percent}, $p < 0.001$); the small increase in this band over the jaw ring during imagery (0.11 to \SI{0.17}{\deci\bel} in seven sessions, significant in three of them) was not specific to the word. Third, when the signal was restricted to frequencies below \SI{26}{\hertz}, the fixed configuration fell to chance level (\SI{6.79}{\percent}, $p = 0.40$), and nested selection below \SI{30}{\hertz} did not reach significance (\SI{7.17}{\percent}, $p = 0.20$). The above-chance accuracy of the fixed configuration therefore depends on the 26 to \SI{45}{\hertz} range, in which cortical beta and low-gamma activity overlap with the lower part of the muscle spectrum. By contrast, transfer from articulated to imagined speech remained significant below \SI{26}{\hertz} (see \emph{Transfer from articulated speech} below).}

\begin{figure}[!htbp]
\centering
\figureornote{\textwidth}{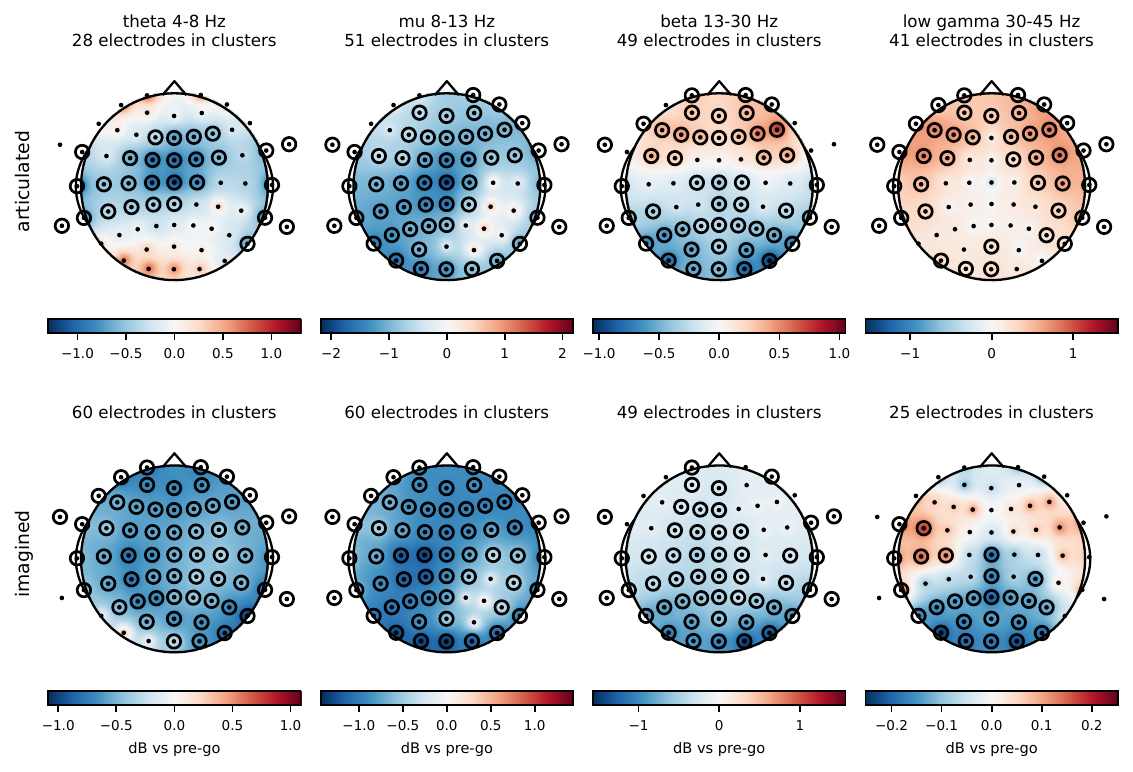}
\caption{Change in band power from the \SI{500}{\milli\second} before the go
signal to 0.4--\SI{1.9}{\second} after it, in decibels, on the trials without a
blink in the production window. Rows: articulated and imagined speech; columns:
theta, mu, beta and low gamma. Each map has its own scale, centred on zero (red,
increase; blue, decrease), because the articulated changes would otherwise flatten
the imagined maps. Circled electrodes belong to a cluster significant by spatial
cluster permutation, which controls the family-wise error within each map; the
count above each map includes clusters of either sign.}
\label{fig:erders}
\end{figure}

\paragraph{Band power.} Relative to the \SI{500}{\milli\second} before the go
signal, imagined production was accompanied by a desynchronisation in theta, mu
and beta over most of the scalp (clusters of 60, 60 and 49 of 64 electrodes, mean
$-0.59$, $-0.88$ and \SI{-0.49}{\deci\bel}, all $p < 0.001$), reaching
\SI{-1.28}{\deci\bel} in mu over left central electrodes (C3, CP1), while
low-gamma power barely changed (\SI{-0.18}{\deci\bel} over 19 posterior electrodes, \SI{+0.16}{\deci\bel} over 6 frontal ones); in
articulated trials low-gamma power rose instead (\SI{+0.55}{\deci\bel} over 41
electrodes; Figure~\ref{fig:erders}). This desynchronisation is the same for all
fifteen words and says nothing about which word was imagined. \new{The baseline showed a blank screen and the production window the asterisks, so part of the widespread decrease, in particular over posterior electrodes, may be visual. The mu decrease was larger over left than right central electrodes (C3, C5, CP1 and CP3 against C4, C6, CP2 and CP4: $-1.12$ against \SI{-0.34}{\deci\bel}, difference \SI{-0.78}{\deci\bel}, $p < 0.001$, same sign in seven of eight sessions), the lateralisation expected from speech motor imagery in a right-handed speaker, and in the same direction as in articulated speech (difference \SI{-1.23}{\deci\bel}, $p < 0.001$, eight of eight sessions).}

\paragraph{Session compensation.} Per-session Riemannian recentring improved
decoding across sessions where there was a signal: on articulated speech it
raised the covariance tangent-space decoder from 16.3 to \SI{23.8}{\percent}
and the filter-bank decoder from 13.7 to \SI{16.2}{\percent}, whereas on
imagined speech the filter-bank decoder reached \SI{8.02}{\percent} without and
\SI{8.18}{\percent} with recentring, an indistinguishable difference (paired
$p = 0.85$). Euclidean alignment \citep{he2020} did not change imagined decoding
either. With it, the four models reached 7.12 to
\SI{7.85}{\percent} (best, filter-bank tangent space, $p_{\text{Holm}} = 0.22$),
and none differed from the same model without compensation or with Riemannian
recentring on the same trials (differences of $-0.6$ to $+0.5$ point, all paired
$p_{\text{Holm}} = 1.0$). On
articulated speech the same alignment added 6.6 points to the covariance
tangent-space decoder (16.3 to \SI{22.9}{\percent}) and 6.7 points to common
spatial patterns (18.0 to \SI{24.7}{\percent}; both paired
$p_{\text{Holm}} = 0.001$), as much as Riemannian recentring (difference $-1.0$
point, $p_{\text{Holm}} = 0.63$): the compensation works where there is a signal
to align.

\paragraph{Deep networks.} The two convolutional networks did no better than
the fixed configuration on imagined speech: EEGNet reached \SI{6.90}{\percent}
($p = 0.33$) and ShallowConvNet \SI{6.68}{\percent} ($p = 0.49$), at chance and
1.1 and 1.3 points below the filter-bank tangent space without recentring on the
same trials (\SI{8.02}{\percent}; paired $p_{\text{Holm}} = 0.22$ for both). On
articulated speech they reached 30.7 and \SI{29.5}{\percent}
($p_{\text{Holm}} < 0.001$), 17.0 and 15.8 points above the same configuration
(\SI{13.7}{\percent}; paired $p_{\text{Holm}} < 0.001$) and level with xDAWN
(\SI{30.5}{\percent}): learning spatial filters from the data improves decoding when a strong
signal is present, but cannot create a decodable signal where none exists.

\begin{figure}[!htbp]
\centering
\figureornote{\textwidth}{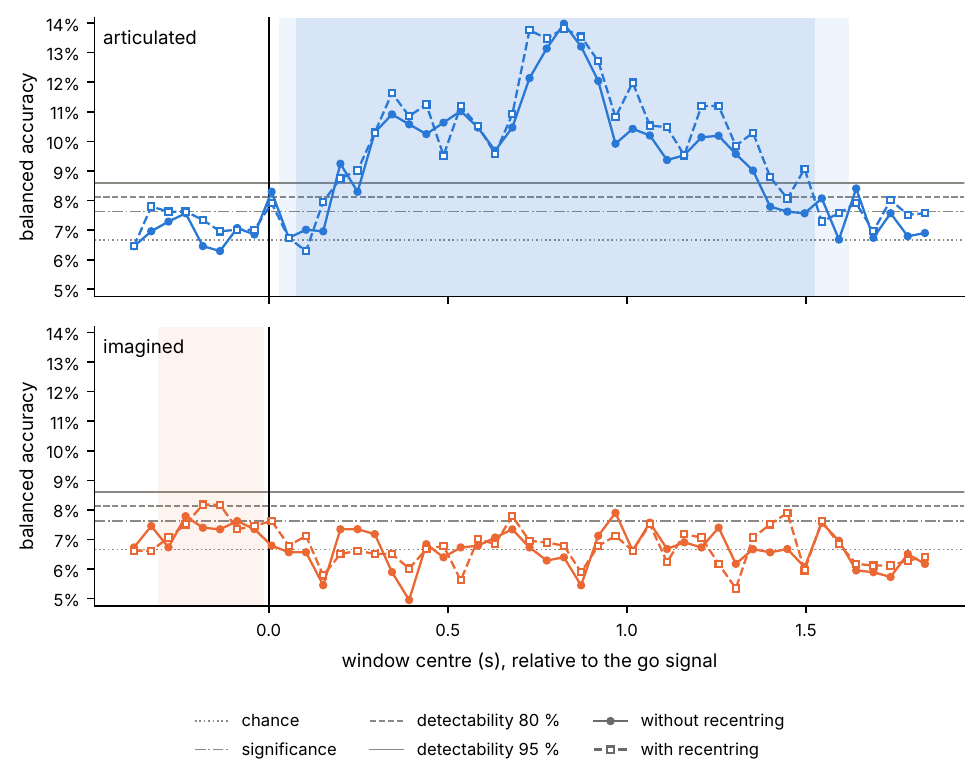}
\caption{Fifteen-word decoding in \SI{250}{\milli\second} windows sliding by
\SI{50}{\milli\second}, leave-one-session-out: tangent space of the window
covariance with shrinkage LDA, without (filled circles, solid line) and with
(open squares, dashed line) per-session recentring, plotted at the window centre
relative to the go signal (vertical line). Horizontal lines: chance, significance
threshold, and detectability at 80 and \SI{95}{\percent} power for the trial count
of each condition. Shaded spans: temporal clusters significant by cluster
permutation, which controls the family-wise error over windows. Top, articulated;
bottom, imagined.}
\label{fig:timeresolved}
\end{figure}

\paragraph{Time course.} In \SI{250}{\milli\second} windows
(Figure~\ref{fig:timeresolved}), articulated words were decoded throughout
production, from 0.08 to \SI{1.52}{\second} after the go signal (cluster
$p = 0.001$; peak \SI{13.98}{\percent} for the window centred at
\SI{0.82}{\second}; with recentring 0.03 to \SI{1.62}{\second}, peak
\SI{13.81}{\percent}), and not before it. Imagined words were decoded in no window
of production: without recentring no cluster reached significance (peak
\SI{7.90}{\percent} at \SI{0.97}{\second}), and with recentring the only cluster
lay before the go signal, from $-0.31$ to \SI{-0.01}{\second} (peak
\SI{8.18}{\percent} centred at \SI{-0.18}{\second}; cluster $p = 0.038$, or
0.076 after Bonferroni correction for the two decoders). \new{No time-locked event during production carries word information that the \SI{2}{\second} window would have diluted; an event whose latency varies across trials would escape this analysis, but the convolutional networks, trained on shifted crops and averaged across them at test, are robust to such variation and also remained at chance. The} one interval that carries imagined word information precedes production, when the participant had read the cue and was waiting for the go signal.

\paragraph{Transfer from articulated speech.} A decoder trained on the articulated
trials of the other sessions read imagined trials at \SI{8.68}{\percent} (tangent
space with shrinkage LDA, recentred; $p_{\text{Holm}} = 0.035$ over 25
configurations), and adding the articulated trials to imagined training gave
\SI{8.51}{\percent} ($p_{\text{Holm}} = 0.038$). Neither differed from
imagined-to-imagined decoding on the same test trials (differences of $-1.3$ to
$+1.3$ points, all paired $p_{\text{Holm}} = 1.0$). Below \SI{26}{\hertz} the transfer persisted
(\SI{8.51}{\percent}, $p_{\text{Holm}} = 0.037$), in both directions (imagined to
articulated, \SI{8.63}{\percent}, $p_{\text{Holm}} = 0.015$), whereas
imagined-to-imagined decoding below \SI{26}{\hertz} reached at most
\SI{7.29}{\percent} ($p = 0.15$). Without the jaw-ring and occipital electrodes,
no transfer configuration survived correction: articulated-to-imagined decoding
from the other sessions reached at most \SI{8.06}{\percent}
($p_{\text{Holm}} = 0.20$; below \SI{26}{\hertz}, \SI{8.01}{\percent},
$p_{\text{Holm}} = 0.35$), and the best configuration of the family, trained on
articulated trials of the same session, \SI{8.34}{\percent}
($p_{\text{Holm}} = 0.055$). \new{Without either group alone, transfer no longer reached significance either}:
without the jaw ring (54 channels) articulated-to-imagined decoding from the other
sessions reached at most \SI{7.46}{\percent}, and without the occipital electrodes
(56 channels) \SI{7.39}{\percent}, with no configuration of either variant above
the detectability bound or surviving correction. \new{For the configuration that reached \SI{8.68}{\percent}, removing the jaw ring, the occiput or both lowered transfer by 1.6, 1.5 and 1.6 points, a decrease that was itself not significant after correction (paired $p_{\text{Holm}} = 0.072$, 0.052 and 0.072), so the transfer is too small to be attributed to any group of electrodes.}

\paragraph{Coarser contrasts and representational similarity.} Grouping the
fifteen words into fewer classes (onset class, pharyngeal presence, category of
use, yes against no) lowers the detectability bound, but across 220
configurations of five contrasts only one survived Holm correction inside its
family of 44 (onset class, sub-block grouping with recentring, \SI{16.45}{\percent} against \SI{14.29}{\percent}
chance, $p_{\text{Holm}} = 0.035$); it stays below its own bound and fell to
\SI{14.61}{\percent} ($p = 0.32$) leave-one-session-out. Across these 220 configurations, the mean of every null
distribution differed from chance by at most 0.001. No theoretical dissimilarity model (onset
class and voicing, pharyngeal presence, semantic category, orthographic distance,
cue length) correlated with the neural dissimilarities after Holm correction in
either condition, and the orthographic model was flat on imagined speech
($\rho = -0.038$). The mean crossnobis dissimilarity exceeded its null
distribution for articulated speech ($p = 0.005$) but not for imagined speech
($p = 0.20$).

\paragraph{Summary.} \new{Table~\ref{tab:practices} lists the checks that a decoding result on this corpus should pass, each illustrated by an imagined-speech result that would appear positive without it.}

\begin{table}[!htbp]
\centering
\footnotesize
\caption{\new{Checks that a decoding result on this corpus should pass, each illustrated by an imagined-speech result that would appear positive without it} (fifteen words; chance
\SI{6.67}{\percent}, significance threshold \SI{7.63}{\percent}, detectability at
\SI{80}{\percent} power \SI{8.13}{\percent}).}
\label{tab:practices}
\setlength{\tabcolsep}{4pt}
\renewcommand{\arraystretch}{1.2}
\begin{tabular}{@{}>{\raggedright\arraybackslash}p{3.1cm}>{\raggedright\arraybackslash}p{2.9cm}>{\raggedright\arraybackslash}p{3.3cm}>{\raggedright\arraybackslash}p{4.3cm}@{}}
\toprule
practice & apparent result & control & after the control \\
\midrule
best of 32 fixed configurations
  & \SI{8.18}{\percent}, $p = 0.006$ uncorrected
  & correction for the configurations searched; nested selection
  & $p_{\text{Holm}} = 0.19$; nested selection \SI{7.62}{\percent}, $p = 0.056$ \\
transfer from articulated speech (other sessions)
  & \SI{8.68}{\percent}, $p_{\text{Holm}} = 0.035$
  & removing the jaw-ring or the occipital electrodes
  & \SI{7.46}{\percent} and \SI{7.39}{\percent}; no configuration significant after correction\new{; decrease of 1.5 to 1.6 points, not significant ($p_{\text{Holm}} \geq 0.05$)} \\
time-resolved decoding, \SI{250}{\milli\second} windows
  & one cluster, $p = 0.038$ (with recentring)
  & timing of the cluster relative to the go signal
  & $-0.31$ to \SI{-0.01}{\second}, before production; no cluster during production \\
\bottomrule
\end{tabular}
\end{table}

\begin{newtext}
\section{Usage notes}
\label{sec:usage}

Beyond the classification of words, the corpus supports several uses. Its eight sessions allow cross-session generalisation and session alignment to be studied within one speaker, and its paired conditions allow articulated and imagined speech to be compared on the same words and days, including transfer between them. The synchronised audio gives the acoustic onset and duration of every articulated trial, for analyses aligned to speech onset and for the alignment of EEG with acoustic or phonetic representations. The spectral changes that accompany each condition (Figure~\ref{fig:erders}) can serve as a check of task engagement. The corpus can also be used to fine-tune EEG foundation models and to calibrate decoders quickly for new Darija speakers \citep{belfrouh2026odyssey}, and the annotations of Table~\ref{tab:words} allow phonological contrasts specific to Darija to be tested. The BIDS copy can be read directly with MNE-Python and MNE-BIDS. Users should keep in mind that all trials come from one speaker who was a member of the research team, that the imagined block always preceded the articulated one, and that no electromyography was recorded (Section~\ref{sec:discussion}).
\end{newtext}

\section{Discussion}
\label{sec:discussion}

\new{We release an EEG corpus of fifteen Moroccan Darija words, imagined and articulated, recorded from one native speaker over eight sessions and validated independently of any decoding, together with a benchmark for decoding it.} The recording quality was good in every session (Section~\ref{sec:validation}). \new{Articulated speech was decoded at \SI{30.5}{\percent} across sessions against \SI{6.67}{\percent} chance, and session alignment improved its decoding. Imagined speech stayed at the resolution limit of the corpus, and the evaluation protocol of the benchmark separated what the corpus resolves from three results that would have appeared positive without it (Table~\ref{tab:practices}).}

Articulated speech carried far more decodable information than imagined speech:
supervised spatial filtering added fourteen points to the first and a
non-significant point and a half to the second (Section~\ref{sec:articulated}),
and two convolutional networks gained 16 to 17 points on the first and nothing
on the second (Section~\ref{sec:imagined}). Two explanations could account for this difference: the information decoded in
articulated speech may come from another source, such as peripheral activity
during production, or imagined speech may carry the same information at a much
lower signal-to-noise ratio. Transfer from articulated to imagined speech was
tested to decide between them. A decoder trained on articulated trials classified
imagined trials above the detectability bound, but no better than a decoder
trained on imagined trials, and adding articulated trials to the imagined
training set did not improve decoding (Section~\ref{sec:imagined}). This transfer
did not rely on high-frequency muscle activity, since it remained significant
below \SI{26}{\hertz}, but it depended on the electrodes: without the jaw-ring
electrodes, without the occipital electrodes or without both groups, it was no
longer significant, and removing both groups lowered it no more than removing
either group alone. A transfer carried by a localised source would not behave
this way, whereas an effect at the resolution limit of the corpus, whose
significance depends on a few tenths of a percentage point, would. The only
imagined-speech information located in time preceded production: it was found
in the \SI{500}{\milli\second} before the go signal, at one posterior electrode
and in the only significant time-resolved cluster, after the participant had read
the written cue, which was identical in both conditions. This information may
therefore reflect the reading of the cue rather than speech imagery, and the
transfer between conditions is not evidence that articulated and imagined speech
share a neural representation. Imagined production nonetheless produced a broad
theta-to-beta desynchronisation, strongest in mu over left central electrodes
and without the low-gamma increase of articulation: the participant engaged in
the task differently from overt production, but not in a way that carries word
identity at the resolution of this corpus.

The articulated results also bear on how muscular contamination is controlled.
Comparing electrode subsets is the field's usual control for it, and this corpus shows why it cannot, on its own, tell whether decoded information comes from muscle:
eight occipital electrodes with no speech function decode articulated words, as
volume conduction predicts for any source that reaches the whole scalp\new{; in another corpus, two lip electrodes outperformed the full scalp montage \citep{adeika2026}}. A window
that precedes production shows whether the decoded information is concurrent
with it, but cannot separate muscle from cortical motor activity. Separating them
requires a dedicated electromyographic derivation, which we recommend as the
minimum for reports of overt-speech decoding, alongside the temporal control.

The imagined results, in turn, show how an effect at the resolution limit should
be read. The imagined estimates, from 7.62 to \SI{8.18}{\percent}, sit at the resolution
limit of \num{1800} trials: around the significance threshold
(\SI{7.63}{\percent}) and below the \SI{95}{\percent}-power detectability bound
(\SI{8.60}{\percent}). The best fixed configuration is
significant by permutation but does not survive correction for the 32
configurations searched; the estimate from nested selection, which no choice of
pipeline inflates, is lower and does not reach significance
(\SI{7.62}{\percent}, $p = 0.056$). Both belong in the record, and together they show that this corpus does not
resolve imagined-speech decoding: whatever
effect exists lies at or below its resolution limit. These values are not
comparable with the accuracies usually reported: across 57 EEG speech-decoding
studies with three or more classes, mostly four to thirteen words or phonemes, the
best reported accuracies have a median of \SI{71.8}{\percent} (interquartile
range 47.7--\SI{88.8}{\percent}), \new{mostly under within-subject evaluation \citep{belfrouh2026review}, which overestimates accuracy on held-out sessions or speakers (Section~\ref{sec:intro}).}
Coarser contrasts, such as phonological classes of words, would lower the
detectability bound at no collection cost; they deserve confirmatory testing in
new recordings, with the configuration and the word annotation fixed in advance
and with a classifier evaluated on words held out from training.

These conclusions have limits. The main one is the single participant: the corpus
says nothing about variability between individuals and cannot support
subject-independent modelling. What eight sessions and \num{1800} trials per
condition buy instead is enough data within one speaker to measure
cross-session generalisation, and to run the controls that decide
whether a result means what it looks like. The field has many single-session
multi-subject corpora and few of the other kind. Deep sampling of one individual
is an established design in neuroimaging \citep{poldrack2015,liu2024}, and in
speech decoding the amount of data per participant has proved decisive: in a
single Japanese speaker recorded with 128-channel EEG over 48 days, overt-speech
decoding accuracy fell from \SI{48}{\percent} to \SI{2.5}{\percent} when the
training data were reduced from 175 to about 10 hours \citep{sato2024}, and the same, weaker trend holds across 723 participants
reading or listening to words \citep{dascoli2025}. Chisco follows the same logic for imagined speech, with three
participants recorded over five days \citep{zhang2024chisco}. Results from one
speaker need replication in others; rapid cross-subject calibration
\citep{belfrouh2026odyssey} is one way to carry a model trained on this corpus to
new Darija speakers.

The protocol included no imagery-compliance measure, so trials where attention
lapsed can be neither identified nor excluded, and \new{such lapses can only lower the accuracies reported here}. The audio bounds one form of non-compliance (\SI{98.6}{\percent} of
imagined trials stayed below the range of articulated speech) but not lapses of
attention; interleaved attention questions, as in Nieto
et~al.~\cite{nieto2022}, are one option.

Condition order was not counterbalanced: the imagined block always came first, so
condition is confounded with time on task (fatigue, impedance drift, gel drying)
\citep{porbadnigk2009}. This affects comparisons between conditions, not decoding
inside the imagined condition; future sessions should alternate the order.

No electromyography was recorded. Other corpora record perioral EMG
\citep{nieto2022,sato2024,sato2026}, which flags contaminated trials, and a second
version of this protocol should do the same. The above-chance accuracy of the
fixed imagined configuration depends on 26--\SI{45}{\hertz}, where cortical beta and low-gamma rhythms mix with the
tail of muscle activity; muscle activity above \SI{55}{\hertz} carried no word information,
but a contribution between 26 and \SI{45}{\hertz} cannot be excluded without EMG.
Near-identical neighbouring electrodes in the frontal and left parietal rows
reduce the effective number of channels there.

The cue was written, in the Arabizi transcription the participant reads daily.
The orthographic model is flat on imagined speech (Section~\ref{sec:imagined}), but
the information present before the go signal (Figures~\ref{fig:topo}
and~\ref{fig:timeresolved}) means a contribution of the written cue cannot be
excluded; an auditory cue would avoid the question.

\section{Conclusion}

\new{We release DarijaEEG, which provides, for the first time to our knowledge, an EEG corpus of imagined and articulated speech in Moroccan Darija recorded over eight sessions, together with a benchmark that predefines training and test partitions, reports every accuracy with the resolution of the corpus, and recomputes every number from the raw recordings in a single execution. Its reference results set the baseline that new methods will have to beat under this protocol. Articulated speech is decoded well across sessions, from information concurrent with production and spread over the scalp, with a peripheral contribution that only electromyography could isolate, and session alignment improves it. Imagined speech is not decoded beyond the resolution limit of the corpus: the estimate that pipeline selection does not inflate is not significant, and no representation is distinguishable from another; imagery nonetheless produces a desynchronisation distinct from that of articulation.}

\new{The evaluation protocol matters as much as the data. Three imagined-speech results that would have appeared positive did not pass its checks: (1) the best of 32 pipelines did not survive correction for the configurations searched or nested selection; (2) transfer from articulated speech was no longer significant without either the jaw-ring or the occipital electrodes; and (3) the only time-resolved information preceded production. Reporting accuracies with the detectability bound, with nested selection and with temporal controls makes positive results trustworthy and negative ones informative, and is what we would want from the studies we read.}

\data{The analysis code is at \url{https://github.com/SanaeBelfrouh/UGRDarijaEEG}.
A single command recomputes every number and figure of this paper from the raw
recordings. The pipeline was validated on simulated recordings, in which an
implanted effect must be recovered and pure noise must yield none. Its output
\texttt{results/\new{configurations\_table}.csv} lists
every configuration evaluated, and \texttt{results/\new{manuscript\_numbers}.csv} the
source of every number cited here. The eight XDF files of the sessions, with EEG, \new{the original} audio and markers, a BIDS copy of the same recordings and the
word list are deposited on the Open Science Framework
(\url{https://osf.io/2n7f9}), accessible to reviewers through a view-only link and
public, with a DOI \new{and a CC BY 4.0 licence}, on acceptance. \new{The predefined partitions of the benchmark are released with the code.}
}

\ack{This work was carried out during a research visit to the University of
Granada, Spain. We thank the University of Granada for hosting this visit, and the
Department of Signal Theory, Telematics and Communications and the Mind, Brain
and Behavior Research Center (CIMCYC) for access to their facilities and
recording equipment.}

\funding{This work was supported by grants PID2022-141378OB-C22 and
AIA2025-163317-C32 funded by MICIU/AEI/10.13039/501100011033 and ERDF/EU.}

\roles{\textbf{Sanae Belfrouh:} Conceptualization, Methodology, Investigation,
Data curation, Formal analysis, Software, Visualization, Writing -- original
draft. \textbf{Fatima Zahra Salmam:} Supervision, Writing -- review \& editing.
\textbf{Rahhal Errattahi:} Supervision, Project administration, Writing -- review
\& editing. \textbf{Owais Mujtaba Khanday:} Writing -- review \& editing.
\textbf{Mohamed Baha Ben Ticha:} Methodology, Writing -- review \& editing.  \textbf{Marc Ouellet:} Investigation, Resources, Writing -- review \&
editing. \textbf{Jose A. Gonzalez-Lopez:} Conceptualization, Resources, Funding acquisition, Supervision, Writing -- review \& editing}

\section*{Conflict of interest}

None declared.


\end{document}